\documentclass{article}
\usepackage[preprint]{neurips_2025}
\usepackage[utf8]{inputenc}
\usepackage[T1]{fontenc}
\usepackage{hyperref}
\usepackage{url}
\usepackage{booktabs}
\usepackage{amsmath,amssymb}
\usepackage{microtype}
\usepackage{xcolor}
\usepackage{graphicx}
\usepackage{multirow}
\usepackage{tabularx}
\usepackage{tikz}
\usepackage{placeins}
\usetikzlibrary{positioning,arrows.meta,fit,calc,shapes.geometric,patterns}

\definecolor{optc}{HTML}{F0441C}  
\definecolor{jevc}{HTML}{2A78D6}

\newcommand{\optio}{Optio}
\newcommand{\jh}{Jev head}
\newcommand{\opt}{\texttt{[OPT]}}
\newcommand{\choice}{\textsc{Choice}}
\newcommand{\noul}{\textsc{Noul}}
\newcommand{\score}{\textsc{Score}}
\newcommand{\optiomark}{\raisebox{-0.1em}{\includegraphics[height=0.82em]{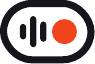}}}
\newcommand{\linkicon}[2][1.05em]{\raisebox{-0.18em}{\includegraphics[height=#1]{figures/#2}}\,}
\title{\optiomark\hspace{0.32em}Optio-Audio-Jev:\\[4pt]\Large An Open, Truly Unified Interface for Audio Decisions}

\author{%
  Sergio Burdisso$^{1}$ \quad
  Hasindri Watawana$^{1,2}$ \quad
  Diego A. Moreno-Galván$^{1,3}$ \quad
  Shashi Kumar$^{1,2}$ \\
  {\bf Yanis Labrak}$^{1}$ \quad
  {\bf Dairazalia Sánchez-Cortés}$^{1}$ \quad
  {\bf Esaú Villatoro-Tello}$^{1}$ \quad
  {\bf Petr Motlicek}$^{1,4}$ \\
  \textsuperscript{1}Idiap Research Institute, Martigny, Switzerland \\
  \textsuperscript{2}EPFL, Lausanne, Switzerland \\
  \textsuperscript{3}Centro de Investigación en Matemáticas (CIMAT), Guanajuato, México \\
  \textsuperscript{4}Brno University of Technology, Brno, Czech Republic \\
  \texttt{sergio.burdisso@idiap.ch} \\[8pt]
  {\small\hypersetup{pdfborder={0 0 0}}%
  \linkicon{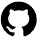}\href{https://github.com/idiap/optio-audio-jev}{github.com/idiap/optio-audio-jev} \qquad
  \linkicon[1.3em]{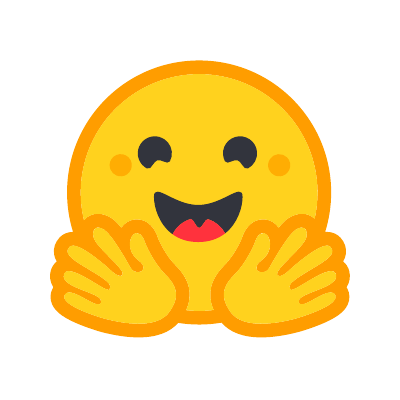}\href{https://huggingface.co/collections/Idiap/optio-audio-jev}{Models}}
}

\begin{document}
\maketitle

\begin{abstract}
Audio models are increasingly asked for decisions rather than text: which emotion a speaker conveys, whether a voice is a deepfake, how natural a synthetic voice sounds.
System One models such as Qwen-Audio-Jev answer such questions in one forward pass with calibrated probabilities, but read them from fixed-size heads, one per decision type, with one trained row per option position.
These heads fail beyond the option counts seen in training and cannot go past a hard cap.
We introduce Optio, a readout that scores each option by its content: an \opt{} token follows every option, and its hidden state is compared with the decision state by a dot product.
A single readout thus gives a truly unified interface: any number of options, and all three decision types (choice, yes/no and rating).
Trained with the same recipe on two open backbones, Optio matches our reimplementation of the Qwen-Audio-Jev head on the training tasks, and degrades slowly where Qwen-Audio-Jev falls towards a random guess: on ESC-50 questions with 50 options, 46 of them never seen in training, Qwen-Audio-Jev reaches only 23\,\% accuracy, while Optio reaches 84--91\,\%; with more than 200 options, far beyond the 64 that Qwen-Audio-Jev can handle, Optio still reaches 73--81\,\%.
The Qwen-Audio-Jev checkpoints show the same limits as our reimplementation.
We release our models, Optio-Audio-Jev, fully open: to our knowledge, they are the first audio decision models that keep, and measure, the backbone's text generation capability, released with their weights, training code, full training recipe and a documented design study, all under Apache-2.0.
\end{abstract}

\section{Introduction}
\label{sec:intro}
Much of what software asks of a model is a decision rather than a text: route this call, flag this clip, rate this voice.
The possible answers are given in the request, and the caller needs a probability for each of them that it can threshold, rank or combine.
A classifier with a fixed label set returns such probabilities in one forward pass, but only for the questions and labels it was trained on; a large language model can be asked any question about any options, but answers in text, without a calibrated distribution over the options, and with answers that change with the wording and the option order~\citep{zheng2024selectors}.
\emph{System One models}, introduced by Jev~\citep{almeida2026jev}, combine the two: a language model reads the question and an open list of options, and returns a calibrated probability for each option in one forward pass, for picking options (\choice{}), yes/no questions (\noul{}) and ratings (\score{}); they are trained with Reinforcement Learning for Calibrated Decisions (RLCD).

\begin{figure}[t]
\centering
\includegraphics[width=\linewidth]{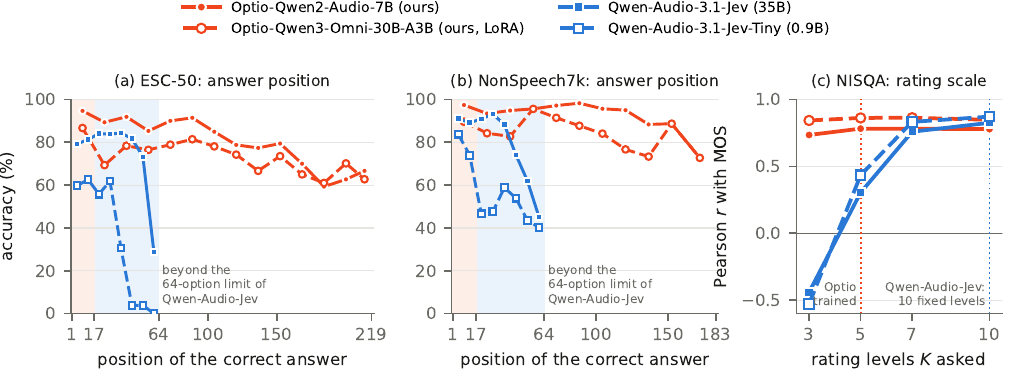}
\caption{Our released Optio models keep working far beyond what they saw in training, while the Qwen-Audio-3.1-Jev models released by \citet{qajrelease} collapse abruptly before reaching their 64-option cap and on rating scales other than their own.
(a, b) Accuracy by the position of the correct answer: trained on questions with only up to 17 options (shaded orange), our models answer questions with all 183--219 options in one pass, more than ten times as many, while theirs fall steeply as the answer nears their hard limit of 64 options.
(c) Rating quality (correlation with the listeners' mean opinion score) when the question asks for $K$ levels: trained on questions with only 5 levels (dotted orange), ours rate equally well at every $K$, while theirs fall steeply as $K$ moves away from the 10 fixed levels of their rating head, to the point of contradicting the listeners at $K = 3$.
Details in \S\ref{sec:released}.}
\label{fig:teaser}
\end{figure}

Qwen-Audio-Jev~\citep{qaj2026} brings this interface to audio, but its \emph{readout}, the part of the model that turns the backbone's hidden states into a probability for each option, is a set of fixed-size heads on the state where the answer would start: one trained row per option position, up to 64, and one per rating level, up to 10.
A row learns only if some training question has that many options, and a level keeps the meaning it had in training: the list of options is open in principle, but in practice only up to the sizes seen in training.
Figure~\ref{fig:teaser} shows the consequence on Qwen-Audio-3.1-Jev and Qwen-Audio-3.1-Jev-Tiny, the models released by \citet{qajrelease}, the authors of Qwen-Audio-Jev: their accuracy collapses as the correct answer moves towards the 64th option, the most they can be asked, and their ratings go against the listeners' judgement when a question asks for three levels instead of ten.

\begin{figure}[t]
\centering
\begin{tikzpicture}[
  font=\footnotesize, >=Stealth, x=1cm, y=1cm,
  tok/.style={draw=black!45, fill=white, rounded corners=0pt, inner sep=2.2pt, minimum height=4.6mm,
              font=\scriptsize\ttfamily, anchor=west},
  opt/.style={tok, draw=optc!90!black, text=optc!90!black, line width=0.6pt},
  dec/.style={draw=black!55, dashed, fill=white, inner sep=2.2pt, minimum height=4.6mm,
              font=\scriptsize\scshape, anchor=east},
  bb/.style={draw=black!50, rounded corners=5pt, fill=black!10, inner sep=0pt},
  state/.style={circle, draw=black!70, fill=white, inner sep=0pt, minimum size=2.2mm},
  lin/.style={trapezium, trapezium angle=70, trapezium stretches=true, shape border rotate=180, draw, line width=0.6pt,
              inner sep=2pt, minimum height=6.5mm, align=center},
  jlin/.style={lin, draw=jevc!85!black, fill=jevc!22},
  olin/.style={lin, draw=optc!85!black, fill=optc!20},
  oopt/.style={olin, dashed, fill=optc!8},
  dot/.style={circle, draw=optc!85!black, fill=optc!20, line width=0.6pt, inner sep=0.5pt, minimum size=5mm},
  res/.style={font=\scriptsize, align=center, text=black!80},
  lbl/.style={anchor=west, font=\small},
  st/.style={font=\scriptsize, inner sep=1.5pt},
  inp/.style={draw=black!15, line width=0.3pt},
]
\def\W{13.2}
\node[lbl] at (0, 0.62) {\textbf{(a) Jev head} (Qwen-Audio-Jev): one state, a fixed-size linear head per decision type};
\node[tok] (a1) at (0, 0) {<audio>};
\node[tok, right=1mm of a1] (a2) {question};
\node[tok, right=1mm of a2] (a3) {(0) a cafe\quad (1) a park\quad (2) a street};
\node[dec] (ad) at (\W, 0) {decision};
\node[bb, fit={(0,-0.62) (\W,-1.12)}] (abb) {};
\node at (abb.center) {audio LLM};
\draw[->] (ad.south) -- (ad.south |- abb.north);
\foreach \n in {a1, a2, a3} \draw[inp] (\n.south) -- (\n.south |- abb.north);
\node[state] (h) at ($(ad.south |- abb.south)+(0,-0.45)$) {};
\draw (ad.south |- abb.south) -- (h);
\node[st, right=1pt of h] {$h$};
\node[jlin] (wc) at (2.4, -2.55) {$W_C\in\mathbb{R}^{64\times d}$};
\node[jlin] (wn) at (6.6, -2.55) {$W_N\in\mathbb{R}^{1\times d}$};
\node[jlin] (ws) at (10.8, -2.55) {$W_S\in\mathbb{R}^{10\times d}$};
\coordinate (bus) at ($(h)+(0,-0.42)$);
\draw (h) -- (bus) -- (bus -| wc.north);
\foreach \w in {wc, wn, ws} \draw[->] (\w.north |- bus) -- (\w.north);
\node[st, anchor=south west, text=black!60] at ($(bus -| wc.north)+(0.05,0.02)$) {routed by decision type};
\node[res, below=1mm of wc] {64 rows, one per option position: at most 64 options;\\[-1pt]rows past the training counts never learn};
\node[res, below=1mm of wn] {\noul{} (yes/no)};
\node[res, below=1mm of ws] {10 rows, one per level: at most 10 levels};
\begin{scope}[yshift=-4.6cm]
\node[lbl] at (0, 0.62) {\textbf{(b) \optio}: one readout for every decision type, one score per option};
\node[tok] (b1) at (0, 0) {<audio>};
\node[tok, right=1mm of b1] (b2) {question};
\node[tok, right=1mm of b2] (b3) {\#1: a cafe};
\node[opt, right=0.3mm of b3] (o1) {[OPT]};
\node[tok, right=1mm of o1] (b4) {\#2: a park};
\node[opt, right=0.3mm of b4] (o2) {[OPT]};
\node[tok, right=1mm of o2] (b5) {\#3: a street};
\node[opt, right=0.3mm of b5] (o3) {[OPT]};
\node[dec] (bd) at (\W, 0) {decision};
\node[bb, fit={(0,-0.62) (\W,-1.12)}] (bbb) {};
\node at (bbb.center) {audio LLM};
\foreach \n in {o1, o2, o3, bd} \draw[->] (\n.south) -- (\n.south |- bbb.north);
\foreach \n in {b1, b2, b3, b4, b5} \draw[inp] (\n.south) -- (\n.south |- bbb.north);
\foreach \n/\l in {o1/o_1, o2/o_2, o3/o_3, bd/q} {
  \node[state] (s\n) at ($(\n.south |- bbb.south)+(0,-0.45)$) {};
  \draw (\n.south |- bbb.south) -- (s\n);
  \node[st, right=1pt of s\n] {$\l$};
}
\node[oopt, minimum width=6.4cm] (B) at ($(so1)!0.5!(so3) + (0,-0.95)$) {$B\in\mathbb{R}^{r\times d}$};
\node[oopt, minimum width=1.9cm] (A) at ($(sbd)+(0,-0.95)$) {$A\in\mathbb{R}^{r\times d}$};
\foreach \n in {so1, so2, so3} \draw[->] (\n) -- (\n |- B.north);
\draw[->] (sbd) -- (A.north);
\node[dot] (dp) at (10.6, -3.35) {$\cdot$};
\draw[->] ($(B.south east)+(-0.5,0)$) |- (dp.west);
\draw[->] (A.south) |- (dp.east);
\node[anchor=north east, font=\footnotesize, align=right] (fo) at (\W, -3.8) {$z_k = q^{\top}o_k$ (scaled),\quad $p_k = \mathrm{softmax}_k\, z_k$};
\draw[->] (dp.south) -- (dp.south |- 0,-3.8);
\coordinate (obus) at (10.6, -4.5);
\draw (dp.south |- fo.south) -- (obus) -- (2.4, -4.5);
\foreach \x in {2.4, 6.6, 10.8} \draw[->] (\x, -4.5) -- (\x, -4.78);
\node[st, anchor=south west, text=black!60] at (2.45, -4.48) {the same readout for every decision type};
\node[res, anchor=north] at (2.4, -4.8) {\choice: $p(\text{cafe}), p(\text{park}), p(\text{street})$;\\[-1pt]any number of options};
\node[res, anchor=north] at (6.6, -4.8) {\noul{} (yes/no): the options \emph{no}, \emph{yes};\\[-1pt]$p(\text{yes})$ is the answer};
\node[res, anchor=north] at (10.8, -4.8) {\score: one option per level;\\[-1pt]value = expected level};
\end{scope}
\begin{scope}[yshift=-10.6cm, every node/.append style={font=\scriptsize}]
\node[tok] (l1) at (0,0) {token};
\node[anchor=west] (t1) at (l1.east) {input};
\node[opt, right=1mm of t1] (l2) {[OPT]};
\node[anchor=west] (t2) at (l2.east) {new token};
\node[bb, minimum width=8mm, minimum height=4mm, right=1mm of t2] (l3) {};
\node[anchor=west, align=left] (t3) at (l3.east) {backbone\\[-2pt](fine-tuned, anchored)};
\node[state, right=1mm of t3] (l4) {};
\node[anchor=west] (t4) at (l4.east) {hidden state};
\node[jlin, minimum height=4mm, minimum width=7mm, inner sep=1pt, right=1mm of t4] (l5) {\phantom{x}};
\node[anchor=west] (t6) at (l5.east) {new, trained};
\node[oopt, minimum height=4mm, minimum width=7mm, inner sep=1pt, right=1mm of t6] (l7) {\phantom{x}};
\node[anchor=west] at (l7.east) {optional};
\end{scope}
\end{tikzpicture}
\caption{Two readouts of the same decision state: the final-layer state at the last prompt position, from which the LM head would predict the first answer token ($h$ for the Jev head, $q$ for \optio{}).
The Jev head of Qwen-Audio-Jev multiplies it by a fixed-size linear head per decision type, with one row per option position (up to 64) or rating level (up to 10), so the options themselves reach the score only through this state.
\optio{} follows every option with an \opt{} token and scores option $k$ by the dot product of the decision state with the state $o_k$ at its \opt{} token, optionally through low-rank maps $A$, $B$ (dashed) shared by all options: nothing is tied to an option position, so any number of options or levels fits.
Grey lines: the prompt entering the audio LLM; arrows: the states each readout reads.}
\label{fig:optio}
\end{figure}
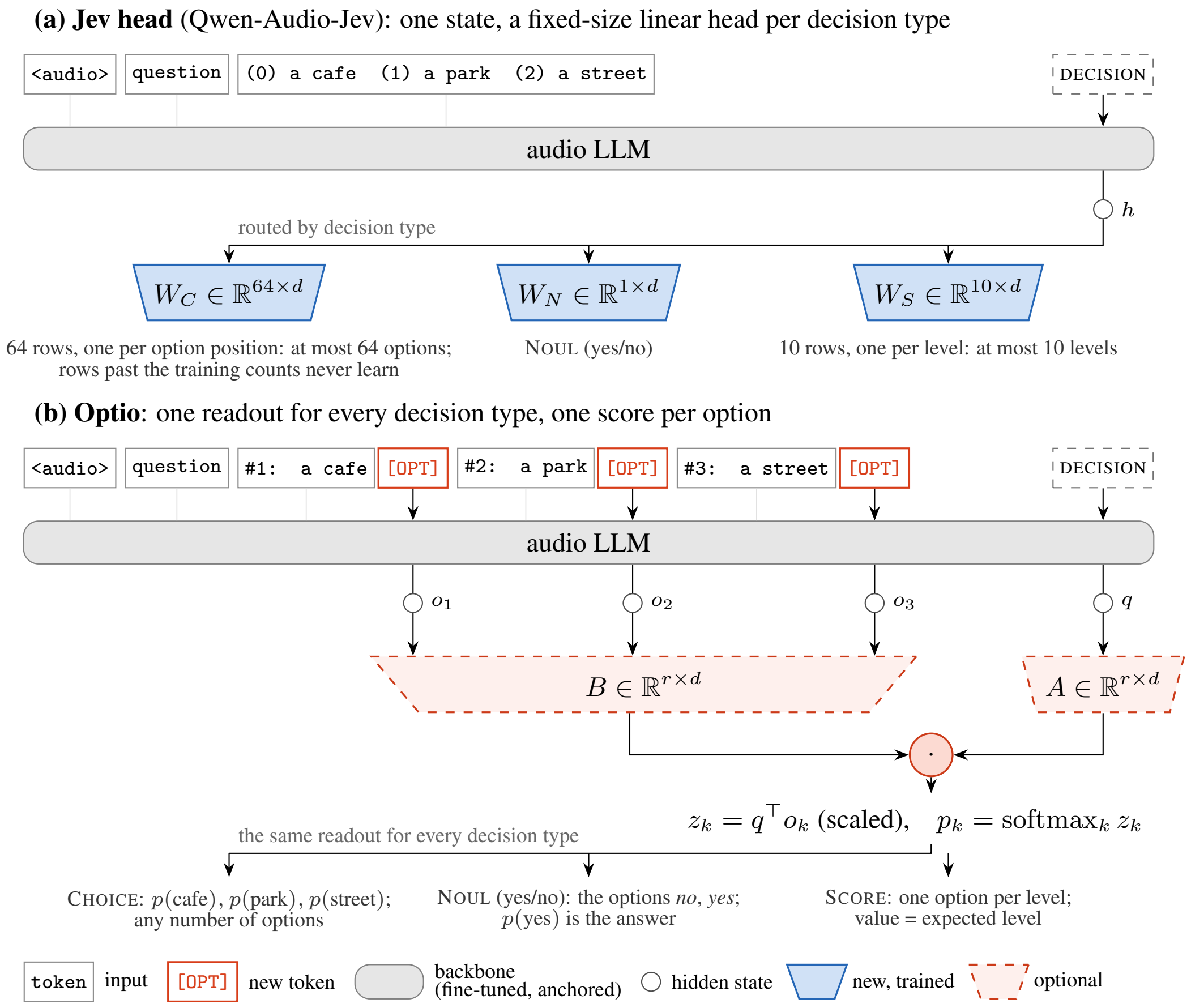

We present Optio-Audio-Jev, built on \optio{} (Latin for \emph{choice}; Figure~\ref{fig:optio}), a readout that scores the options of a request the way the language-model head scores its vocabulary.
Each option in the prompt is followed by a new token, \opt{}, and the model scores each option by the dot product between the state at the decision position and the state at its \opt{} token: one attention read, with the decision state as the query and one key per option.
A yes/no question is two options and a rating question is one option per level, so one readout serves all three decision types, and none of its parameters depends on how many options or levels a question has: it needs only the \opt{} embedding and one scale, with optional low-rank maps for extra capacity.
It leaves the language-model head untouched, so the model can still answer in free text, and, likely because it asks of the backbone's final states only what that head already asks of them, a dot product with what is to be scored, training it disturbs that ability less than training a separate head (\S\ref{sec:generation}).

To isolate the readout, we reimplement the Jev head of Qwen-Audio-Jev on two open backbones, Qwen2-Audio-7B~\citep{chu2024qwen2audio} (full fine-tuning) and Qwen3-Omni-30B-A3B~\citep{xu2025qwen3omni} (LoRA), and train both readouts with the same data, losses, backbone anchoring and RLCD.
Throughout the paper, \jh{} denotes this reimplementation, and Qwen-Audio-3.1-Jev the released models, which we test separately (\S\ref{sec:released}).
Four findings stand out.
\emph{Parity in-domain:} on the 15 test sets of the training tasks the two readouts are level, within seed noise except for ratings on Qwen2-Audio, where the gap comes from a stronger backbone anchor rather than from the readout (\S\ref{sec:indomain}).
\emph{Far beyond the training sizes:} on ESC-50 questions with 50 options, 46 of them never seen in training, the Jev head drops to 23\,\% accuracy while \optio{} keeps 84--91\,\%; with 219 options, far more than the 13 of any training question, \optio{} still reaches 73--81\,\%, and it reads rating scales of other lengths from the prompt (\S\ref{sec:sizes}).
The released Qwen-Audio-3.1-Jev models show the same limits, so the limits come from the fixed-size head, not from our reimplementation (\S\ref{sec:released}).
\emph{Generation preserved:} the \optio{}-trained Qwen2-Audio transcribes as well as the model it started from and captions better, while training the Jev head lowers both (\S\ref{sec:generation}).
\emph{Following the question:} adding off-question and reworded options to the training data makes \optio{} follow the question rather than what is merely true of the clip: with options that describe the clip but do not answer the question, its accuracy drops by 3 points instead of 17, on both backbones (\S\ref{sec:robust}).

Our contributions:
\begin{itemize}
\item \optio{}, a readout that scores options as the LM head scores tokens, so a single readout serves every decision type and nothing in it depends on the number of options or levels (\S\ref{sec:method});
\item a controlled comparison with an open reimplementation of Qwen-Audio-Jev on two backbones, with stress tests beyond its evaluation that reveal the same limits in the Qwen-Audio-3.1-Jev models released by its authors (\S\ref{sec:results});
\item an augmented training recipe that largely removes a weakness we find in audio decision models, including the recently released Qwen-Audio-3.1-Jev models: picking an option that is true of the clip but does not answer the question (\S\ref{sec:robust});
\item the Optio-Audio-Jev models and code (\url{https://github.com/idiap/optio-audio-jev}), fully open under Apache-2.0: to our knowledge, the first audio decision models that keep, and measure, the backbone's ability to generate text, released with their training code, full training recipe and a study of the design choices behind them (Appendix~\ref{app:design}).
\end{itemize}

\section{Related work}
\label{sec:related}
\paragraph{System One models.}
Jev~\citep{almeida2026jev} introduced typed decisions over options given in the request, answered in one pass with calibrated probabilities and trained with RLCD, whose recipe is not published.
Qwen-Audio-Jev~\citep{qaj2026}, from Token Foundry (Alibaba Group), brings the interface to audio on a backbone that is not public~\citep{qwenaudio31}, with the fixed-size heads of \S\ref{sec:intro}, trained with type-specific losses and refined by an RLCD-inspired stage that rewards proper scores~\citep{gneiting2007scoring} of sampled decisions.
AudioJev~\citep{lv2026audiojev} reads the distribution from the next-token logits of one label token per option, which bounds the number of options by the label set (at most 36).
On text decision benchmarks, open LLMs read through their option-letter logits already match Jev without training~\citep{geuter2026inner}.
We keep the recipe of Qwen-Audio-Jev and change only the readout.

\paragraph{Scoring options.}
Reading option letters through the language-model head~\citep{robinson2023mcq} ties the answer to letter tokens and makes it sensitive to the order and labels of the options~\citep{zheng2024selectors}.
Scoring each candidate by a learned match with its own representation avoids this: pointer networks~\citep{vinyals2015pointer} output attention over input positions, UniMC~\citep{yang2022unimc} places a marker before each option in an encoder and casts yes/no questions as multiple choice, jina-reranker-v3~\citep{wang2025jina} compares the state at a token after each document with the state at a token after the query, and CLAP~\citep{elizalde2023clap} compares an audio embedding with one text embedding per label.
Independently of this work and in the same period, the text decision model Drex~\citep{dhankhar2026drex} arrived at a similar readout, matching the state at a marker after each option with the state at a final decision token through learned 256-dimensional projections; ASOM~\citep{bellversoler2026asom} brings typed decisions to speech emotion by comparing an audio embedding from a frozen speech encoder with a text embedding of each option.
\optio{} uses one marker token per option inside an audio LLM, needs no projection on a fully fine-tuned backbone, and keeps the language-model head for text generation.

\paragraph{Following the question, calibration and forgetting.}
Multimodal models often answer from one part of the input: VQA models from the question alone~\citep{goyal2017vqa}, and audio LLMs describe the sounds of a clip well but often fail questions about whether a given sound is present~\citep{kuan2024understanding}; our off-question options test the opposite case, options that are true of the clip but do not answer the question.
Fine-tuning an audio LLM on a narrow task mixture can erode its general abilities~\citep{tang2024salmonn,hsiao2025forgetting}; we anchor the weights to their initial values with L2-SP~\citep{li2018l2sp}, measure what remains on MMAU~\citep{sakshi2024mmau}, MMSU~\citep{wang2026mmsu}, MMAR~\citep{ma2025mmar} and in free-text generation, and report calibration as ECE~\citep{guo2017calibration}.

\section{Method}
\label{sec:method}

\subsection{Readouts}
\label{sec:readouts}
A request (audio, question, answer specification) is serialised into the backbone's chat prompt and run through the backbone once.
Let $H\in\mathbb{R}^{T\times d}$ be the final-layer states, standardised with fixed per-dimension statistics estimated once on training data.
The \textsc{decision} position is the last position of the prompt, where the first answer token would be generated, so its state is the one the language-model (LM) head reads to predict that token; nothing is generated.

\paragraph{The \jh{}.}
The \jh{} reads $h$, the state at the \textsc{decision} position, with one linear head per decision type~\citep{qaj2026}:
\begin{equation}
  \ell^{C} = W_C h + b_C \in \mathbb{R}^{64},\qquad
  \ell^{N} = w_N^\top h + b_N \in \mathbb{R},\qquad
  \ell^{S} = W_S h + b_S \in \mathbb{R}^{10}.
  \label{eq:jev}
\end{equation}
A \choice{} question with $n$ options uses $p = \operatorname{softmax}(\ell^C_{1:n})$, a \noul{} question $p(\text{yes}) = \sigma(\ell^N)$, and a \score{} question with $K$ levels $p = \operatorname{softmax}(\ell^S_{1:K})$.
The option text reaches the logits only through $h$, and row $k$ of $W_C$ is tied to position $k$ in the list, whatever option sits there.

\paragraph{\optio{}.}
Options are written inline, each followed by a new special token: \texttt{\#1: a cafe \opt{} \#2: a park \opt{} \dots}.
Let $q$ be the state at the \textsc{decision} position (the same state $h$ that the \jh{} reads) and $o_k$ the state at the $k$-th \opt{} token.
Option $k$ receives
\begin{equation}
  z_k = e^{s}\,\frac{q^\top o_k}{\sqrt{d}}, \qquad p_k = \operatorname{softmax}_k(z_k),
  \label{eq:optio}
\end{equation}
with one learned scale $s$, initialised to 0.
The readout's only parameters are the \opt{} embedding, one trained vector initialised from the embedding of the word ``option'', and $s$: $d + 1$ in total, none of them tied to an option position.
The same readout serves all three decision types: a \choice{} question lists its $n$ options, a \noul{} question is the option pair (\emph{no}, \emph{yes}), with the optional statement of what \emph{yes} means in the prompt as in Qwen-Audio-Jev, so that $p(\text{yes}) = \sigma(z_{\text{yes}} - z_{\text{no}})$, and a \score{} question lists its $K$ levels as options, lowest first.

\paragraph{Optional maps.}
The readout can be given capacity of its own by comparing the two states through learned maps,
\begin{equation}
  z_k = \frac{(A q)^\top (B o_k)}{\sqrt{r}}, \qquad A, B \in \mathbb{R}^{r\times d},
  \label{eq:optiomap}
\end{equation}
where $r$ is the number of features on which the decision state and each option are compared, like the head dimension of an attention layer.
Every option goes through the same $B$, so no parameter is tied to an option position or to a number of options; $A$ starts as a scaled copy of a random $B$, so that both maps learn from the first step (Appendix~\ref{q:init}).
The maps matter only when the backbone cannot freely reshape its own states: the fully fine-tuned Qwen2-Audio gives almost the same results without them, so we use none there; on Qwen3-Omni, where LoRA adapts only attention projections, they help, and $r = 64$, the number of \choice{} rows of the \jh{}, already matches $r = 512$ (Appendix~\ref{app:rank}).

\paragraph{Why it works.}
\optio{} trains the \textsc{decision} state to point at the state of the right option.
Eq.~\eqref{eq:optio} is a single attention read, with $q$ as the query and one key $o_k$ per option, whose output is the attention distribution itself, as in pointer networks~\citep{vinyals2015pointer}.
It is also how the LM head scores the next token, by a dot product of the \textsc{decision} state with one output embedding per vocabulary entry: without maps, \optio{} is exactly an LM head whose vocabulary is the options of the request, each represented by the state the backbone computed for it, whereas the \jh{} compares the same state with learned rows that belong to positions in a list, not to options.
Three properties follow.
There are as many keys as options, so no parameter depends on $n$ or $K$ and no key is left untrained.
Each key is computed from its option's text: under causal attention $o_k$ has read the audio, the question and options $1,\dots,k$, so an unseen label such as an ESC-50 class gets a meaningful key (adding the mean state of the option's text does not help; Appendix~\ref{q:span}).
And comparing states by dot products is what the backbone already does, in every attention layer and in its LM head.
The causal order also has a cost: $o_k$ cannot see the options after it, and late options in a long list sit at depths the training prompts never reached (\S\ref{sec:counts}).
Finally, neither readout replaces anything in the backbone: the same forward pass also gives the next-token distribution, so the model can still answer in free text (\S\ref{sec:generation}).

\subsection{Supervised objectives}
\label{sec:sft}
Each example contributes only the loss of its own decision type~\citep{qaj2026}; the batch loss is the mean.
With $p$ the predicted distribution over the question's options (Eqs.~\ref{eq:jev}, \ref{eq:optio}) and $t$ the target distribution, both readouts use the same three losses.

\paragraph{\choice.}
Categorical cross-entropy over the $n$ options, $\mathcal{L}_C = -\sum_{k=1}^{n} t_k \log p_k$.
All our \choice{} sets have a hard label, so the target $t$ is one-hot and the loss is $-\log p_{\text{gold}}$.

\paragraph{\noul.}
Binary cross-entropy with a soft target $t\in[0,1]$: $\mathcal{L}_N = -t\log p(\text{yes}) - (1-t)\log\bigl(1-p(\text{yes})\bigr)$.
For \optio{} this is the two-way softmax cross-entropy over (\emph{no}, \emph{yes}).

\paragraph{\score.}
Let $s\in[0,1]$ be the example's gold score, normalised from the dataset's scale (a MOS on 1--5 gives $s = (\text{MOS}-1)/4$).
Its position on the level scale $0,\dots,K-1$ is $u = (K-1)s$, and the target puts all its mass on the two levels around $u$: $t_{\lfloor u\rfloor} = 1 - (u - \lfloor u\rfloor)$ and $t_{\lfloor u\rfloor + 1} = u - \lfloor u\rfloor$, so its expected level is exactly $u$ (one-hot when $u$ is a level).
For example, MOS 3.4 with $K = 5$ gives $s = 0.6$, $u = 2.4$, and weights 0.6 and 0.4 on levels 2 and 3.
With the predicted and target expected levels $\hat{\ell} = \sum_k k\,p_k$ and $\ell^\star = \sum_k k\,t_k$ ($= u$) and the cumulative distributions $P_m = \sum_{k\le m} p_k$ and $T_m = \sum_{k\le m} t_k$,
\begin{equation}
  \mathcal{L}_S = \underbrace{-\sum_{k} t_k \log p_k}_{\text{cross-entropy}}
  + w_{\text{cdf}}\,\underbrace{\frac{1}{K-1}\sum_{m=0}^{K-2} (P_m - T_m)^2}_{D:\ \text{CDF distance}}
  + w_{\text{mean}}\,\operatorname{SmoothL1}(\hat{\ell} - \ell^\star),
  \label{eq:score}
\end{equation}
with $w_{\text{cdf}} = 0.25$ and $w_{\text{mean}} = 0.10$.
The predicted score is $\hat{\ell}$ mapped linearly back to the dataset's scale.

\paragraph{Anchoring.}
Qwen-Audio-Jev reports MMAU, MMSU and MMAR only for its fine-tuned model, so its results do not show how much its training reduced the base model's general ability.
Trained with that recipe as published, our reimplementation falls below zero-shot on these held-out benchmarks (on MMAU / MMSU / MMAR by 8.0 / 3.7 / 9.9 points on Qwen2-Audio and 5.9 / 5.5 / 15.6 on Qwen3-Omni; Appendix~\ref{app:replication}).
We therefore pull the trainable backbone weights $\theta$ (all weights with full fine-tuning, the LoRA~\citep{hu2022lora} factors otherwise) towards their initial values $\theta_0$ with a decoupled L2-SP update~\citep{li2018l2sp} after the optimiser step,\footnote{On Qwen3-Omni after every step; on Qwen2-Audio every 10 steps, with $10\lambda$ in place of $\lambda$.}
\begin{equation}
  \theta \leftarrow \theta - \eta\,\lambda\,(\theta - \theta_0),
  \label{eq:anchor}
\end{equation}
where $\eta$ is the current learning rate; like decoupled weight decay, its strength does not depend on Adam's gradient scaling.
The anchor is applied to both readouts, during SFT and RLCD; the readout parameters are not anchored.

\subsection{Reinforcement learning for calibrated decisions}
\label{sec:rlcd}
RLCD~\citep{qaj2026} continues from the SFT checkpoint and treats each question as a one-step bandit.
The policy is the readout's distribution $p$ over the question's $K$ outcomes (the $n$ options, the two answers of a yes/no question, or the $K$ levels), and the target is the observed outcome $y$.
The objective is the Brier score plus, for \score{}, the ranked probability score,
\begin{equation}
  \mathcal{R}(p, y) = \sum_{k} \bigl(p_k - \mathbf{1}[k = y]\bigr)^2
  + \frac{\lambda}{K-1}\sum_{m=0}^{K-2} \bigl(P_m - \mathbf{1}[y \le m]\bigr)^2,
  \label{eq:brier}
\end{equation}
with $\lambda = 0.25$ for \score{} and $0$ otherwise.
With the kernel $\kappa(a,b) = \mathbf{1}[a=b] + \frac{\lambda}{K-1}\sum_{m=0}^{K-2}\mathbf{1}[a\le m]\,\mathbf{1}[b\le m]$, $\mathcal{R}(p,y) = \mathbb{E}_{a,b\sim p}\,\kappa(a,b) - 2\,\mathbb{E}_{a\sim p}\,\kappa(a,y) + \kappa(y,y)$, so it can be estimated from sampled decisions.
For each question, $M = 32$ decisions $a_1,\dots,a_M$ are drawn from the exploration policy $\mu = (1-\epsilon)\,p + \epsilon/K$ with $\epsilon = 0.05$ and importance-weighted by $w_r = p_{a_r}/\mu_{a_r}$.
Each sample's return and its leave-one-out baseline are
\begin{align}
  G_r &= 2\,\kappa(a_r, y) - \frac{2}{M-1}\sum_{s\ne r} w_s\,\kappa(a_r, a_s), \\
  b_r &= \frac{2}{M-1}\sum_{s\ne r} w_s\,\kappa(a_s, y)
       - \frac{2}{(M-1)(M-2)}\sum_{s\ne r}\ \sum_{t\notin\{r,s\}} w_s\, w_t\,\kappa(a_s, a_t),
\end{align}
and the loss is
\begin{equation}
  \mathcal{L}_{\text{RLCD}} = -\frac{1}{M}\sum_{r=1}^{M} \operatorname{sg}\bigl[w_r\,(G_r - b_r)\bigr]\,\log p_{a_r},
  \label{eq:rlcd}
\end{equation}
where $\operatorname{sg}$ stops the gradient.
Its expected gradient is $\nabla_\theta\,\mathcal{R}(p, y)$, which we check numerically in our tests.
The anchor of Eq.~\eqref{eq:anchor} stays on during RLCD.
Both readouts produce a distribution over the question's outcomes, so RLCD applies to them unchanged.

\section{Experimental setup}
\label{sec:setup}
\paragraph{Backbones and anchor strength.}
We use Qwen2-Audio-7B-Instruct with full fine-tuning and Qwen3-Omni-30B-A3B-Instruct (thinker) with LoRA ($r = 16$); \optio{} uses no maps on the first and maps of rank 64 on the second.
The \jh{} follows~\citep{qaj2026}; the details its report leaves open are listed in Appendix~\ref{app:replication}.
For each readout we take the largest anchor strength $\lambda$ at which the model still learns speaker verification (VoxCeleb1-O), the first task to fail as $\lambda$ grows: $\lambda = 100$ for the \jh{} and 300 for \optio{} on Qwen2-Audio, and $\lambda = 30$ on Qwen3-Omni, chosen on the \jh{} and used unchanged for \optio{} (Table~\ref{tab:lambda}).
The held-out benchmarks were logged during this choice and during development, so our differences from zero-shot on them may be slightly optimistic; the tests behind our main claims (more options, unseen labels, other rating scales, and the question-following probe under the original recipe) were never used for any choice.

\paragraph{Data.}
Table~\ref{tab:tasks} lists the 17 datasets: 11 for training, with 15 tasks, and 6 for evaluation only.
Qwen-Audio-Jev does not list its training data, so we train on the training splits of the datasets it evaluates on, with two deviations: Common Voice zh-CN~\citep{ardila2020cv} replaces DiDiSpeech, which is no longer openly available, and we split In-the-Wild and PodSarc ourselves, keeping speakers and episodes disjoint (Appendix~\ref{app:replication}).
Each readout and backbone is one model, trained on all 15 tasks together, with \choice{} options permuted in every training example.
The evaluation-only datasets are ESC-50~\citep{piczak2015esc} (46 of its 50 labels never appear in training), MMAU (test-mini, 1{,}000 questions), MMSU (5{,}000) and MMAR (1{,}000) for decisions, and LibriSpeech test-clean~\citep{panayotov2015librispeech} and Clotho~\citep{drossos2020clotho} for text generation.

\paragraph{Recipes.}
\emph{Original} denotes the recipe of Qwen-Audio-Jev (the data above, its losses, SFT followed by RLCD) with our backbone anchor added.
\emph{Augmented} adds two changes to the SFT data and leaves everything else, RLCD included, unchanged.
\emph{Off-question options}: with probability 0.5, a \choice{} training example gets 1--4 extra options taken from the labels of other tasks; they are never the answer, and some may be true of the clip (a gender label on an emotion question), so the readout learns to prefer the option that answers the question.
\emph{Option rewording}: options are replaced by paraphrases from a fixed table (e.g.\ \emph{inside a car} $\to$ \emph{car interior}; Appendix~\ref{app:pools}).
Every model is trained with SFT followed by RLCD unless stated otherwise, and results use the original recipe unless marked \emph{augmented}.\footnote{We introduced the augmented recipe after stress tests showed that both the \jh{} and \optio{}, trained with the original recipe, often choose an option that is true of the audio but does not answer the question, and that \optio{} reacts to how the options are worded; \S\ref{sec:robust} describes these tests and their results.}

\paragraph{Metrics and selection.}
\choice: accuracy and ECE; \noul: equal error rate (EER) and ECE; \score: Pearson correlation on the MOS scale.
Held-out benchmarks are reported as accuracy and its difference from the same backbone answering zero-shot through its LM head, by the option letter with the highest next-token logit (prompt in Appendix~\ref{app:prompts}; Qwen2-Audio: 62.2 / 54.74 / 49.9 on MMAU / MMSU / MMAR; Qwen3-Omni: 77.7 / 71.78 / 71.5).
Checkpoints are selected on mean in-domain validation only.
The main tables show one training seed; three seeds of every final model are in Appendix~\ref{q:seed}.

\paragraph{Design choices.}
\label{sec:design}
We trained the alternatives that came up while developing the method and the recipe; Appendix~\ref{app:design} lists them as the 16 questions they answer (Table~\ref{tab:design}), with the numbers of every run.
Four of them shaped the final models: each \opt{} token right after its option rather than all of them after the option list (+2--3 held-out points on Qwen2-Audio), the \opt{} state alone rather than adding the mean state of the option's text, the optional maps started as the map-free readout rather than at zero, and an anchor strength chosen per readout as the largest at which speaker verification still learns.
Training longer, showing a random subset of the options, and post-hoc temperature scaling in place of RLCD did not help a general model.

\begin{table}[t]
\centering\scriptsize
\caption{The 17 datasets: 11 for training (15 tasks) and 6 for evaluation only.
Options / levels as presented in training; Train = training examples.}
\label{tab:tasks}
\setlength{\tabcolsep}{3.5pt}
\begin{tabular}{llllr}
\toprule
Type & Task & Dataset & Options / levels & Train \\
\midrule
\choice{} & acoustic scene & CochlScene & 13 scenes & 55,439 \\
       & instrument family & NSynth & 11 families & 289,205 \\
       & non-speech human sound & NonSpeech7k & 7 sounds & 5,710 \\
       & emotion & MELD & 7 emotions & 9,988 \\
       & speaker gender & Common Voice 11 (zh-CN) & 2 & 10,795 \\
\midrule
\noul{} & yes/no question about a sound & Clotho-AQA & yes / no & 4,691 \\
       & same speaker (two clips) & VoxCeleb1 & yes / no & 80,000 \\
       & sarcasm & PodSarc & yes / no & 8,742 \\
       & genuine vs deepfake speech & In-the-Wild & yes / no & 22,990 \\
\midrule
\score{} & speech quality: overall, noise, coloration, & NISQA & 5 levels each & $5\times$11,020 \\
       & \quad discontinuity, loudness & & & \\
       & naturalness of synthetic speech & BVCC (VoiceMOS 2022) & 5 levels & 4,945 \\
\midrule
\multicolumn{5}{l}{\emph{Evaluation only}} \\
\choice{} & environmental sound (46 of 50 labels unseen) & ESC-50 & 50 & -- \\
       & audio / speech / music questions & MMAU (test-mini), MMSU, MMAR & item-specific, 2--8 & -- \\
Generation & ASR; audio captioning & LibriSpeech test-clean; Clotho eval. & free text & -- \\
\bottomrule
\end{tabular}
\end{table}

\section{Results}
\label{sec:results}

\subsection{In-domain: parity}
\label{sec:indomain}
The first question is the price of generality: does a readout with almost no parameters of its own lose anything on the training tasks?
Within seed noise it does not: over three training seeds, the only significant difference between the readouts is \score{} on Qwen2-Audio (Appendix~\ref{q:seed}), a gap we trace below to the anchor rather than to the readout, so single-set differences should be read with this in mind.
On Qwen2-Audio \optio{} uses no maps: its whole readout is the \opt{} embedding and one scale (4{,}097 parameters, against 0.3\,M for the three heads of the \jh{}), so every decision is read directly from the backbone's own states.
Table~\ref{tab:main} compares the final models under the Qwen-Audio-Jev recipe; every set and both stages are in Appendix~\ref{app:full}, and Figure~\ref{fig:parity} shows the per-set comparison over three seeds.
On Qwen2-Audio, \optio{} is level with the \jh{} on \choice{} accuracy (better on NSynth, 76.5 vs 74.0 after RLCD) and has lower \choice{} ECE on every set; it is behind on VoxCeleb1-O (EER 11.7 vs 9.7) and NISQA loudness, and ahead on Clotho-AQA, PodSarc and In-the-Wild.
On Qwen3-Omni the two are within noise on most sets, with \optio{} clearly ahead on In-the-Wild (EER 3.5 vs 4.9).
On \score{}, \optio{} is behind on Qwen2-Audio (mean Pearson 0.800 vs 0.834 after SFT, mostly NISQA loudness).
The gap is not the cost of a readout without parameters of its own: it comes from the stronger anchor \optio{} uses there ($\lambda = 300$ against 100): with the same $\lambda = 300$ the two readouts are level (0.800 vs 0.801; Table~\ref{tab:lambda}), as they are on Qwen3-Omni, where both use $\lambda = 30$ (0.818 vs 0.813; Table~\ref{tab:main-qwen3}).

\begin{table}[t]
\centering\footnotesize
\setlength{\tabcolsep}{3pt}
\caption{Final models (SFT + RLCD), Qwen-Audio-Jev recipe, test sets: mean over the sets of each decision type, and the held-out benchmarks (change from the same backbone answering zero-shot in brackets).
Bold: the better readout.
Every set and both stages: Appendix~\ref{app:full}.}
\label{tab:main}
\begin{tabular}{llcccccccc}
\toprule
 & & \multicolumn{2}{c}{\choice{}} & \multicolumn{2}{c}{\noul{}} & \score{} & \multicolumn{3}{c}{Held-out accuracy (\%) $\uparrow$} \\
\cmidrule(lr){3-4}\cmidrule(lr){5-6}\cmidrule(lr){7-7}\cmidrule(lr){8-10}
Backbone & Readout & acc.\ $\uparrow$ & ECE $\downarrow$ & EER $\downarrow$ & ECE $\downarrow$ & $r$ $\uparrow$ & MMAU & MMSU & MMAR \\
\midrule
\multirow{2}{*}{Qwen2-Audio} & \jh{} & 81.1 & 7.0 & 16.55 & 6.6 & \textbf{0.831} & 61.9 ($-$0.3) & 55.0 (+0.3) & 44.4 ($-$5.5) \\
 & \optio{} & \textbf{81.9} & \textbf{6.1} & \textbf{15.96} & \textbf{5.0} & 0.800 & \textbf{66.5} (+4.3) & \textbf{57.1} (+2.3) & \textbf{46.8} ($-$3.1) \\
\midrule
\multirow{2}{*}{Qwen3-Omni} & \jh{} & \textbf{78.7} & 3.4 & 12.77 & \textbf{1.8} & 0.810 & \textbf{77.2} ($-$0.5) & \textbf{72.1} (+0.3) & \textbf{70.0} ($-$1.5) \\
 & \optio{} & \textbf{78.7} & \textbf{3.2} & \textbf{12.56} & 2.6 & \textbf{0.815} & 76.2 ($-$1.5) & 72.0 (+0.2) & 65.0 ($-$6.5) \\
\bottomrule
\end{tabular}
\end{table}

\paragraph{Calibration.}
RLCD lowers \choice{} ECE for both readouts (Qwen2-Audio, mean over the \choice{} sets: \jh{} 9.1 $\to$ 7.0, \optio{} 7.8 $\to$ 6.1) at the cost of \noul{} calibration on Clotho-AQA, again for both (\jh{} 2.4 $\to$ 8.3, \optio{} 1.0 $\to$ 8.1; on Qwen3-Omni RLCD lowers it for both).
RLCD uses hard 0/1 outcomes, while 41\,\% of Clotho-AQA's training answers have only 1/3 or 2/3 annotator agreement, so RLCD makes the readout confident on questions that annotators found ambiguous; on the unanimous subset ECE improves for both (7.7 $\to$ 1.6 and 6.9 $\to$ 1.7).
On the other \noul{} sets RLCD improves the calibration of \optio{} (4.4 $\to$ 3.9) but not that of the \jh{} (5.7 $\to$ 6.1).
Scoring RLCD's sampled actions against the annotator agreement instead of hard outcomes keeps Clotho-AQA calibrated (\optio{} ECE 1.4 vs 8.1, at the cost of the unanimous subset; Appendix~\ref{q:soft}), so for sets with soft labels it is probably the better choice; we keep the hard outcomes of Qwen-Audio-Jev for the comparison.

\paragraph{Held-out benchmarks.}
On Qwen2-Audio the \optio{} readout is above zero-shot on MMAU and MMSU (+4.3 / +2.3) where the \jh{} is level, and loses less on MMAR ($-$3.1 vs $-$5.5).
On Qwen3-Omni the picture reverses on MMAR: 65.0 ($-$6.5) for \optio{} vs 70.0 ($-$1.5).
The backbone keeps the ability (answering through its LM head, the same \optio{}-trained backbone scores 72.7, above zero-shot), so the gap lies in the readout, probably because it never saw long, reasoning-style options in training.

\subsection{Beyond the training sizes}
\label{sec:counts}
\label{sec:sizes}
\begin{figure}[t]
\centering
\includegraphics[width=\linewidth]{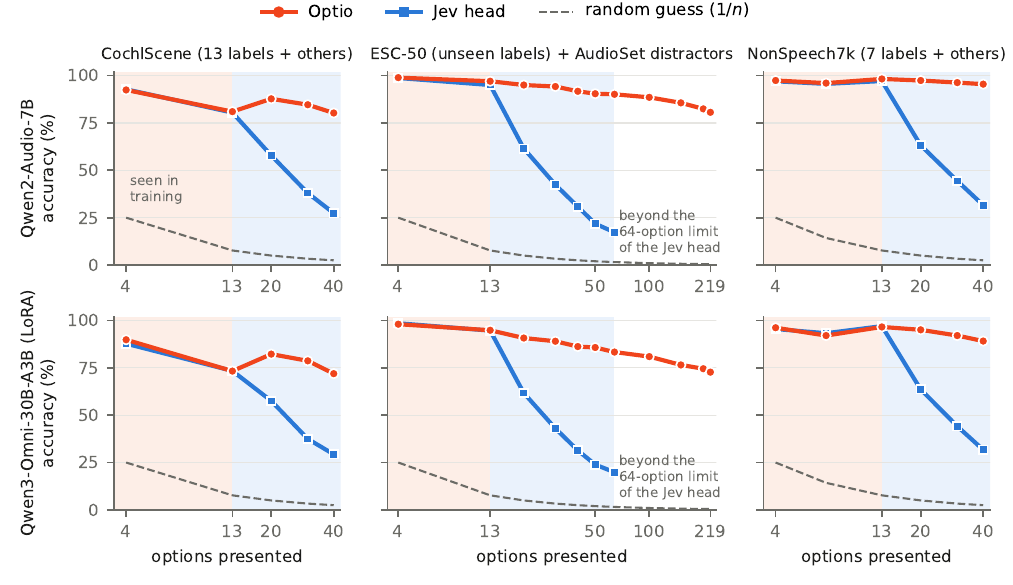}
\caption{Accuracy as more options are presented (Qwen-Audio-Jev recipe; log scale).
Light orange: up to 13 options, the most any training question had; past it the correct option increasingly falls in a \choice{} row of the \jh{} that never received gradient.
Light blue: up to 64 options, the most the \jh{} can be asked.
ESC-50 is never used in training; from 50 options on, every question lists all its labels and adds AudioSet distractors, up to 219 options (Table~\ref{tab:manyopt}).
On Qwen2-Audio, \optio{} has no maps: its readout is the \opt{} embedding and one scale.
Dashed grey: random guess ($1/n$).}
\label{fig:optcount}
\end{figure}

\paragraph{More options.}
The largest \choice{} question in training has 13 options (CochlScene), so only 13 of the 64 \choice{} rows of the \jh{} ever receive gradient; with zero initialisation, rows 14--64 keep logit~0 for every input.
We re-ask each \choice{} test question with $n$ options: the gold label plus others drawn from the dataset's labels and the pooled labels of all training tasks, in random order.
Figure~\ref{fig:optcount} shows the result.
Up to 13 options the readouts agree; beyond, the \jh{} falls towards a random guess as the gold label increasingly lands in an untrained row, while \optio{} degrades slowly: it scores the 14th option with the same parameters as the first, so nothing it uses past 13 options was left untrained; on Qwen2-Audio these are only the \opt{} embedding and one scale.
With 40 options on CochlScene, \optio{} keeps 80.2\,\% (Qwen2-Audio) and 71.9\,\% (Qwen3-Omni) against 27.4\,\% and 29.3\,\%; on ESC-50 with all 50 labels, 90.4\,\% and 85.7\,\% against 21.8\,\% and 23.9\,\%.
The released Qwen-Audio-3.1-Jev models fail in the same way once the answer falls in rows that their training questions rarely reached, so this is a limit of the fixed-size head, not of our reimplementation (\S\ref{sec:released}).
MELD is not in the figure, because the pooled labels include \emph{a male speaker}, \emph{a female speaker} and \emph{a human voice}, which describe the clip without answering the question (\S\ref{sec:robust}); without them, MELD with 37 options gives \optio{} 56.7\,\% and 54.7\,\% (59.4\,\% and 62.4\,\% with its own 7 labels) against 18.4\,\% and 20.7\,\% for the \jh{}.

\paragraph{Many more options.}
How far can the option list grow?
ESC-50 has only 50 labels, so to go beyond 50 we add distractors: AudioSet~\citep{gemmeke2017audioset} class names that describe none of the ESC-50 sounds (169 remain after filtering; Appendix~\ref{app:pools}).
Every question lists all 50 ESC-50 labels plus $n-50$ distractors, up to $n = 219$, close to the 255-option limit of Jev~\citep{almeida2026jev}.
Qwen-Audio-Jev cannot be asked more than 64 options, the number of rows of its \choice{} head, and within them our reimplementation answers only 17--23\,\% of the questions (Table~\ref{tab:manyopt}).
\optio{} scores all options in one pass and loses little: from 90.6\,\% (Qwen2-Audio) and 84.2\,\% (Qwen3-Omni) at 50 options to 88.5\,\% and 80.9\,\% at 100, and 80.6\,\% and 72.7\,\% at 219, where a random guess is right 0.5\,\% of the time.
What it loses depends on where the correct option sits in the list, not on the prompt length: with 219 options it is right on 91.6\,\% of the questions whose answer is in the first third of the list and 66.6\,\% when it is in the last third (Qwen3-Omni: 77.0\,\% and 65.6\,\%), although the prompt (about 2.2k text tokens) is well inside the context.
The released 35B Qwen-Audio-3.1-Jev model shows a much steeper position effect within its 64 options, from 79--84\,\% to 29\,\% on ESC-50 (\S\ref{sec:released}).
Training questions have at most 13 options (17 with the augmented recipe), so the model never saw an \opt{} state that deep in a prompt during training.
The augmented recipe gives the same picture (80.9\,\% and 73.4\,\% at 219 options).

\begin{figure}[t]
\centering
\includegraphics[width=\linewidth]{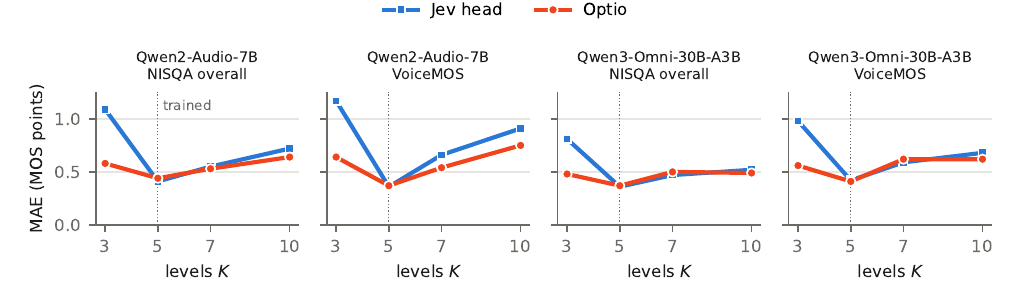}
\caption{Rating questions asked on $K$ levels (training uses only $K = 5$, dotted line): mean absolute error between the predicted and the mean opinion score, on the 1--5 MOS scale.
Values: Table~\ref{tab:levels}.}
\label{fig:levels}
\end{figure}

\paragraph{Other rating scales.}
Every rating question in training has five levels.
We ask the NISQA overall and VoiceMOS test questions again on scales of $K = 3$, 5, 7 and 10 levels, keeping the audio, the targets and the MOS range 1--5, and measure the mean absolute error (MAE) between the predicted and the listeners' mean opinion score (Figure~\ref{fig:levels}).
The \jh{} keeps the meaning each level had in training, whatever scale the prompt describes: with three levels its predictions shift upwards by about one MOS point (Qwen2-Audio NISQA mean prediction 3.60 vs gold 2.59) and its error nearly triples, and with more than five levels the untrained rows take some of the probability and pull the predictions together.
The released Qwen-Audio-3.1-Jev models show the same limit, even more strongly: with three levels their ratings go against the listeners' judgement (\S\ref{sec:released}).
\optio{} reads the levels from the prompt: with $K=3$ its error rises far less (MAE 0.58 vs 1.09 on NISQA and 0.64 vs 1.17 on VoiceMOS on Qwen2-Audio; 0.48 vs 0.81 and 0.56 vs 0.98 on Qwen3-Omni).
On Qwen3-Omni the two are close beyond five levels.
Neither readout fully adapts at $K = 10$, but \optio{} errs less there too (MAE 0.64 vs 0.72 on NISQA and 0.75 vs 0.91 on VoiceMOS on Qwen2-Audio).
With the augmented recipe \optio{} behaves the same way (MAE within 0.06 of the original-recipe \optio{} at every $K$).

\subsection{The released Qwen-Audio-3.1-Jev models share these limits}
\label{sec:released}
After our experiments, \citet{qajrelease}, the authors of Qwen-Audio-Jev, released two models, Qwen-Audio-3.1-Jev (35B parameters) and Qwen-Audio-3.1-Jev-Tiny (0.9B), with their weights and inference code.
Their release gives an independent test of our diagnosis: if the limits we found come from the fixed-size head and not from our reimplementation, these models must show them too.
We stress-test both on the tests above and compare them with our released models, Optio-Qwen2-Audio-7B and Optio-Qwen3-Omni-30B-A3B (augmented recipe).
Their backbones and training data differ from ours, so we compare how accuracy changes under stress, not its level.
We run them with their released code, which reproduces the results reported for them (e.g.\ CochlScene 79.3\,\% against 79.2\,\%)~\citep{qajrelease}.

\paragraph{Number of options.}
\emph{Test:} the many-option test of \S\ref{sec:sizes} on ESC-50 and on NonSpeech7k, each with all its labels and AudioSet distractors (for NonSpeech7k, none a human voice or body makes), with accuracy plotted against the position of the correct answer (Figure~\ref{fig:teaser}a,b); the Qwen-Audio-3.1-Jev models are asked with 64 options, their maximum, and \optio{} with all the options of the pool (219 for ESC-50, 183 for NonSpeech7k); each point is the accuracy over the questions whose correct answer falls in that range of positions, and the shaded areas mark up to 17 options, the most in our training, and up to 64, the most the Qwen-Audio-3.1-Jev models can be asked.
\emph{Result:} both collapse as the answer moves towards the 64th option: on ESC-50 the 35B model answers 79--84\,\% of the questions while the answer is among the first 48 options, but only 29\,\% in positions 57--64, and the Tiny one falls from about 60\,\% to below 4\,\%.
Going from NonSpeech7k's own 7 options to 64 costs them 13 and 34 points, and our models at most 3.2.
Asked the same 64-option questions, our models answer 84--90\,\% of the ESC-50 questions and 89--95\,\% of the NonSpeech7k ones, against 36--75\,\% and 57--80\,\% for the Qwen-Audio-3.1-Jev models.
More than 64 options cannot be asked in one pass at all.
Each extra option makes the question harder, so in Figure~\ref{fig:teaser} our models face a harder task than the Qwen-Audio-3.1-Jev models, not an easier one.
\optio{}, trained on questions with at most 17 options, answers questions with all 219 ESC-50 options (80.9\,\% on Qwen2-Audio, 73.4\,\% on Qwen3-Omni) and all 183 NonSpeech7k options (92.3 and 84.3\,\%) in one pass.
\emph{Takeaway:} the head rows beyond the option counts seen in training do not work, as in our reimplementation, while \optio{} scales to thirteen times more options than it was ever trained on.

\paragraph{Number of rating levels.}
\emph{Test:} the rating-scale test of \S\ref{sec:sizes} (Figure~\ref{fig:levels}): the same NISQA questions rated on $K$ levels, measured here as the correlation with the listeners' mean opinion score (Figure~\ref{fig:teaser}c).
\emph{Result:} the 35B checkpoint rates well with ten levels ($r = 0.83$), the number of rows of its rating head, but its correlation falls to 0.30 with five levels and turns negative with three ($-0.44$), so its ratings then go against the listeners' judgement (Tiny: 0.87, 0.43 and $-0.53$); \optio{} stays between 0.73 and 0.78 on Qwen2-Audio and between 0.84 and 0.86 on Qwen3-Omni.
\emph{Takeaway:} the same limit as with options, seen from the other side: a fixed head answers on the scale it was trained at, whatever scale the question asks for.
Our reimplementation, trained at five levels, keeps the ranking of the clips at other scales ($r$ from 0.78 to 0.88) but places them on the wrong scale, so its error grows (Figure~\ref{fig:levels}); the Qwen-Audio-3.1-Jev models, which rate well only near ten levels, lose even the ranking when fewer levels are asked.

\subsection{Generation is preserved}
\label{sec:generation}
\begin{figure}[t]
\centering
\includegraphics[width=\linewidth]{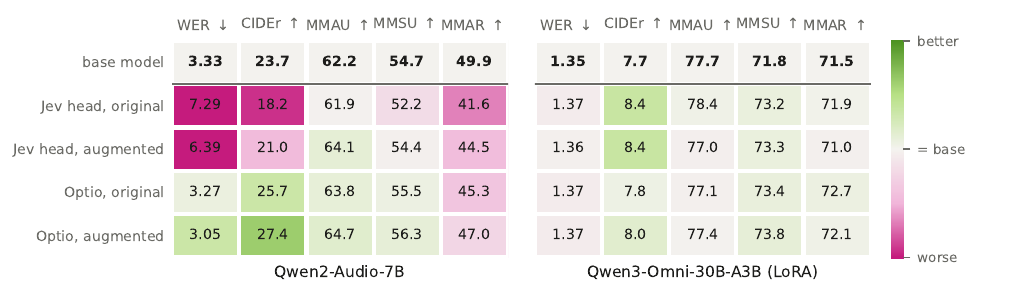}
\caption{The fine-tuned backbones answering through their original LM head: transcription (LibriSpeech test-clean, WER \%), captioning (Clotho, CIDEr $\times$100) and the held-out benchmarks (accuracy \%, option letter; Appendix~\ref{app:prompts}).
Every backbone is trained with our anchor (\S\ref{sec:sft}); WER after Whisper's English text normalisation.
Colour: better (green) or worse (pink) than the base model, relative to its value, in each metric's own direction.}
\label{fig:gen}
\end{figure}

A decision model that can still answer in text is more than a classifier: the same model can decide, transcribe and describe.
Neither readout touches the language-model head, so this ability survives fine-tuning if the backbone does.
How well it answers depends on the training: every model in this section, the \jh{} included, is trained with our backbone anchor (\S\ref{sec:sft}), and following the Qwen-Audio-Jev recipe without it, our backbones fell by up to 16 points below zero-shot on the held-out benchmarks (Appendix~\ref{app:replication}).
Figure~\ref{fig:gen} evaluates MMAU, MMSU and MMAR through the LM head of each fine-tuned backbone.
On Qwen3-Omni (LoRA, $\lambda = 30$) no backbone forgets: on all three benchmarks every model is above zero-shot or at most 0.7 points below it.
On Qwen2-Audio (full fine-tuning) the \optio{}-trained backbone scores 63.8 / 55.52 / 45.3 on MMAU / MMSU / MMAR (zero-shot 62.2 / 54.74 / 49.9), against 61.9 / 52.18 / 41.6 for the one trained with the \jh{}.
The augmented recipe helps both backbones (\optio{} 64.7 / 56.28 / 47.0, \jh{} 64.1 / 54.38 / 44.5); MMAR stays below zero-shot for both.

\paragraph{Open-ended generation.}
The benchmarks above are multiple choice, so we also let each backbone produce free text on two tasks that are not in the training mixture (Figure~\ref{fig:gen}): transcribing LibriSpeech test-clean~\citep{panayotov2015librispeech} (2,620 utterances, word error rate after Whisper's English text normalisation~\citep{radford2023whisper}) and captioning the Clotho evaluation set~\citep{drossos2020clotho} (1,045 clips, five reference captions each, CIDEr~\citep{vedantam2015cider}), with one fixed prompt per task and greedy decoding.
On Qwen2-Audio, with the same prompt for every model, the backbone trained with \optio{} transcribes as well as the Qwen2-Audio-7B-Instruct model it started from (3.05 and 3.27 WER after the augmented and original recipes, against 3.33), while training the \jh{} doubles its WER (6.39 and 7.29); its captions score above the base (27.4 vs 23.7 CIDEr), whereas training with the \jh{} lowers them (21.0 and 18.2).\footnote{All models answer one generic prompt; with its own ASR prompt, the pre-trained (not instruction-tuned) Qwen2-Audio reports 1.6 on this set~\citep{chu2024qwen2audio}.}
Part of this gap comes from the anchor each readout can take: \optio{} still learns every task with an anchor three times stronger than the \jh{} ($\lambda = 300$ against 100, \S\ref{sec:setup}), and at the same $\lambda = 100$ it keeps generation better than the \jh{}, though less well than at 300 (5.73 vs 7.29 WER, 24.5 vs 18.2 CIDEr).
WER stays at the base level without maps and with $r = 64$, and rises with $r = 128$ and 512 (Appendix~\ref{app:rank}): a readout that compares the backbone's own final states, as the LM head does, may keep those states suited to generation.
On Qwen3-Omni, where LoRA adapts only the attention layers and both readouts use the same anchor ($\lambda = 30$), every fine-tuned backbone is within 0.02 WER and 0.7 CIDEr of its base.
Qwen3-Omni's CIDEr is low in absolute terms because its captions are longer (22 words on average, against 14 for Qwen2-Audio), which CIDEr penalises; each model should be compared with its own base.

\paragraph{The released Qwen-Audio-3.1-Jev models.}
They cannot generate text at all: their release keeps only the decision heads and no language-model head.
Whether their training reduced the general ability of their backbones cannot be measured either: no base model is released, and neither their training recipe nor any measure against forgetting, such as our anchor (\S\ref{sec:sft}), is described.

\subsection{Following the question and the option text}
\label{sec:robust}
\begin{figure}[t]
\centering
\includegraphics[width=0.68\linewidth]{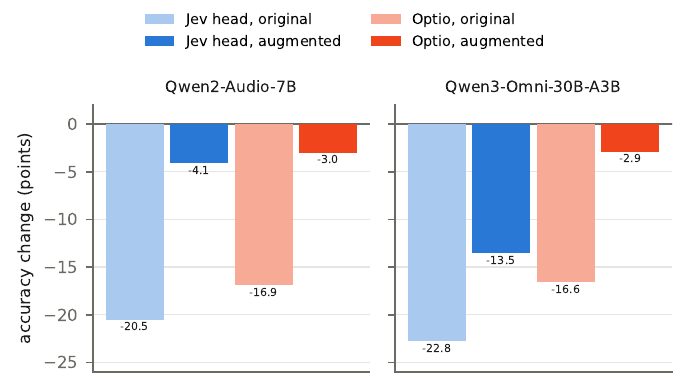}
\caption{Off-question probe on MELD: each emotion question gets three added options that are true of the clip but are not emotions (a male speaker, a female speaker, a human voice).
Change in accuracy (points) from the same questions without them; light: Qwen-Audio-Jev recipe, dark: augmented recipe.
All robustness tests: Table~\ref{tab:robust}.}
\label{fig:probe}
\end{figure}

A readout that compares the decision state with each option could learn a shortcut: pick whichever option is true of the clip, whether or not it answers the question.
The original training data cannot discourage this, because in every training question all options are answers to that question (emotions for an emotion question, scenes for a scene question).
We test for the shortcut on MELD: to each emotion question we add three options that describe the clip but are not emotions (\emph{a male speaker}, \emph{a female speaker}, \emph{a human voice}; at least one of them is true of every clip).
We report the change in accuracy and the share of answers that land on an added option (\emph{picks}).
Under the Qwen-Audio-Jev recipe both readouts often pick one of them: on Qwen2-Audio accuracy drops by 20.5 points for the \jh{} (38.5\,\% of answers on the added options) and by 16.9 for \optio{} (32.5\,\%); on Qwen3-Omni by 22.8 and 16.6 (Figure~\ref{fig:probe}).
As a control (\emph{false options}), adding options of the same kind that are false for the clip, or adding emotions to the gender question, costs neither readout more than 2.6 points, so the drop comes from options that are true but off the question.
This weakness is not specific to our reimplementation: the released Qwen-Audio-3.1-Jev models show it too (end of this section).

\begin{figure}[t]
\centering
\includegraphics[width=0.68\linewidth]{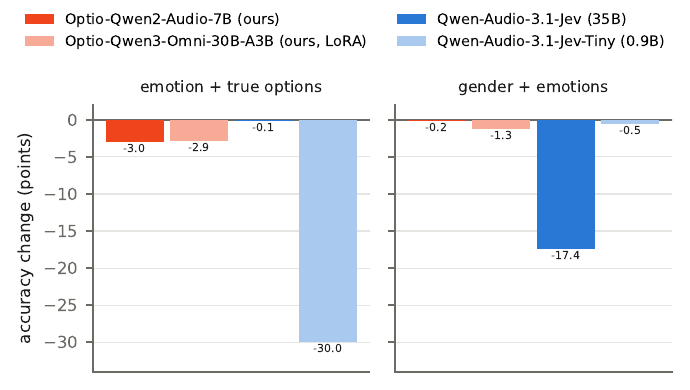}
\caption{The probe of Figure~\ref{fig:probe} on the released models: change in accuracy (points) when options that do not answer the question are added.
\emph{Emotion + true options}: the three options true of the clip added to the MELD emotion question, as in Figure~\ref{fig:probe}; our released models are the \optio{} models of its augmented recipe.
\emph{Gender + emotions}: the seven emotions, among them \emph{neutral}, added to the Common Voice gender question.
Our models lose at most 3.0 points, while each Qwen-Audio-3.1-Jev model breaks on one of the two.}
\label{fig:released}
\end{figure}

\paragraph{Augmented recipe.}
The augmented recipe (\S\ref{sec:setup}) addresses this.
With it the drop on the probe falls to 3.0 points (8.1\,\% of answers on the added options) on Qwen2-Audio and 2.9 (6.2\,\%) on Qwen3-Omni, with in-domain accuracy unchanged (Tables~\ref{tab:robust}, \ref{tab:impr-qwen2} and~\ref{tab:impr-qwen3}); the \jh{} trained with the same recipe is shown for reference.
RLCD keeps the gain: on Qwen2-Audio it leaves validation accuracy at 83.30 (83.39 after SFT) and the probe at $-$3.0 ($-$2.0 after SFT).
The two changes were chosen on this probe and on the rewording test below, so for the augmented recipe these two tests are not unseen conditions; the paraphrases used in training share no wording with those used in the test (Appendix~\ref{app:pools}).

\paragraph{Wording and duplicates.}
Over the four \choice{} sets, replacing the options with paraphrases changes 8.8\,\% (Qwen2-Audio) and 21.1\,\% (Qwen3-Omni) of \optio{}'s answers under the original recipe, against 6.3\,\% and 15.8\,\% for the \jh{}: a readout that reads the option text also reacts to its wording.
The augmented recipe brings \optio{} to 4.7\,\% and 18.8\,\%.
Listing the same wrong option twice costs the \jh{} 1.6 / 2.1 points and \optio{} nothing (it changes by $+$0.1 / 0.0).

\paragraph{The released Qwen-Audio-3.1-Jev models.}
\emph{Test:} the probe above, adding options that do not answer the question but may be true of the clip: options true of every clip, such as \emph{a human voice}, to an emotion question, and the seven emotions, among them \emph{neutral}, to a gender question (Figure~\ref{fig:released}).
\emph{Result:} each checkpoint breaks on one of the two: the Tiny one falls from 53.9\,\% to 23.9\,\% on the emotion question, and the 35B one from 97.8\,\% to 80.4\,\% on the gender question, where 96 of its 107 errors are \emph{neutral}; \optio{} loses at most 3.0 points (59.2\,\% to 56.2\,\%).
\emph{Takeaway:} like our reimplementation under the original recipe, both checkpoints sometimes answer with what is true of the clip rather than what was asked; the weakness depends on training rather than on the readout, since a change to the training data, our augmented recipe, reduces it for both readouts (Figure~\ref{fig:probe}).

\FloatBarrier 
\section{Conclusion and release}
\label{sec:conclusion}
Fixed-size decision heads keep the open option list of a System One model open only up to the sizes seen in training, and the released Qwen-Audio-3.1-Jev models show it.
\optio{} replaces them with one dot-product readout over option tokens, with no parameter tied to the number of options or levels.
With the same recipe it matches the Jev head of Qwen-Audio-Jev in-domain, yet, trained on questions with at most 17 options, it keeps answering questions with more than ten times as many, and on rating scales it was never trained on, while the backbone keeps its ability to generate text.
An augmented training recipe teaches it to answer the question asked rather than pick any option true of the clip, a weakness the released Qwen-Audio-3.1-Jev models share.
Both backbones come from one family (Qwen) and all prompts are in English; other families and languages are left to future work.
We release \href{https://huggingface.co/idiap/Optio-Qwen2-Audio-7B}{Optio-Qwen2-Audio-7B} (full fine-tuning, no maps, $\lambda = 300$) and \href{https://huggingface.co/idiap/Optio-Qwen3-Omni-30B-A3B}{Optio-Qwen3-Omni-30B-A3B} (LoRA, maps of rank 64, $\lambda = 30$), both trained with the augmented recipe (SFT followed by RLCD), under Apache-2.0, the licence of their base models, with code and a server that accepts the Jev request format (\url{https://github.com/idiap/optio-audio-jev}).

\section*{Acknowledgments} This work was supported by the EU Horizon Europe project ELOQUENCE\footnote{\url{https://eloquenceai.eu/}} (grant number 101135916).

\bibliographystyle{plainnat}
\bibliography{references}

@misc{qajrelease,
  author       = {{Token Foundry, Alibaba Group}},
  title        = {{Qwen-Audio-3.1-Jev} and {Qwen-Audio-3.1-Jev-Tiny}: Model Weights and Inference Code},
  howpublished = {\url{https://github.com/QwenAudio/Qwen-Audio-Jev}},
  year         = {2026},
  note         = {Released December 2026},
}

@misc{almeida2026jev,
  author       = {Almeida, Diogo},
  title        = {Introducing System One Models \& {Jev}},
  howpublished = {TypeSafe AI Blog, \url{https://typesafe.ai/blog/introducing-system-one-models-and-jev}},
  year         = {2026},
}

@article{qaj2026,
  author  = {Fang, Ying and Gao, Zhifu and Gu, Qing and He, Jiajun and Jing, Kangqi and Li, Xiangang and Pu, Yu and Wang, Wupeng},
  title   = {{Qwen-Audio-Jev}: A Unified Interface for Audio Decisions},
  journal = {arXiv preprint arXiv:2610.21614v1},
  url     = {https://arxiv.org/abs/2610.21614v1},
  year    = {2026},
}

@article{lv2026audiojev,
  author  = {Lv, Sihan and Li, Zhen and Cao, Zhiqi and Zhang, Jinshan and Li, Ying and others},
  title   = {{AudioJev}: Direct Audio Decisions with Order-Calibrated Probabilities},
  journal = {arXiv preprint arXiv:2610.01293},
  year    = {2026},
}

@article{qwenaudio31,
  author  = {{Qwen-Audio ASR Team}},
  title   = {{Qwen-Audio-3.1-ASR} Technical Report},
  journal={arXiv preprint arXiv:2610.28711},
  year    = {2026},
}

@misc{chu2024qwen2audio,
      title={Qwen2-Audio Technical Report}, 
      author={Yunfei Chu and Jin Xu and Qian Yang and Haojie Wei and Xipin Wei and Zhifang Guo and Yichong Leng and Yuanjun Lv and Jinzheng He and Junyang Lin and Chang Zhou and Jingren Zhou},
      year={2024},
      eprint={2407.10759},
      archivePrefix={arXiv},
      primaryClass={eess.AS},
      url={https://arxiv.org/abs/2407.10759}, 
}

@article{xu2025qwen3omni,
  author  = {Xu, Jin and Guo, Zhifang and Hu, Hangrui and Chu, Yunfei and Wang, Xiong and others},
  title   = {{Qwen3-Omni} Technical Report},
  journal = {arXiv preprint arXiv:2509.17765},
  year    = {2025},
}

@inproceedings{
sakshi2024mmau,
title={{MMAU}: A Massive Multi-Task Audio Understanding and Reasoning Benchmark},
author={S Sakshi and Utkarsh Tyagi and Sonal Kumar and Ashish Seth and Ramaneswaran Selvakumar and Oriol Nieto and Ramani Duraiswami and Sreyan Ghosh and Dinesh Manocha},
booktitle={The Thirteenth International Conference on Learning Representations},
year={2025},
url={https://openreview.net/forum?id=TeVAZXr3yv}
}

@inproceedings{
wang2026mmsu,
title={{MMSU}: A Massive Multi-task Spoken Language Understanding and Reasoning Benchmark},
author={Dingdong WANG and Junan Li and Jincenzi Wu and Dongchao Yang and Xueyuan Chen and Tianhua Zhang and Helen M. Meng},
booktitle={The Fourteenth International Conference on Learning Representations},
year={2026},
url={https://openreview.net/forum?id=yHzCDP1tXw}
}

@article{ma2025mmar,
  title={MMAR: A Challenging Benchmark for Deep Reasoning in Speech, Audio, Music, and Their Mix},
  author={Ma, Ziyang and Ma, Yinghao and Zhu, Yanqiao and Yang, Chen and Chao, Yi-Wen and Xu, Ruiyang and others},
  journal={Proc. NeurIPS},
  year={2025}
}

@InProceedings{li2018l2sp,
  title = 	 {Explicit Inductive Bias for Transfer Learning with Convolutional Networks},
  author =       {LI, Xuhong and Grandvalet, Yves and Davoine, Franck},
  booktitle = 	 {Proceedings of the 35th International Conference on Machine Learning},
  pages = 	 {2825--2834},
  year = 	 {2018},
  editor = 	 {Dy, Jennifer and Krause, Andreas},
  volume = 	 {80},
  series = 	 {Proceedings of Machine Learning Research},
  month = 	 {10--15 Jul},
  publisher =    {PMLR},
  url = 	 {https://proceedings.mlr.press/v80/li18a.html}
}

@inproceedings{
hu2022lora,
title={Lo{RA}: Low-Rank Adaptation of Large Language Models},
author={Edward J Hu and yelong shen and Phillip Wallis and Zeyuan Allen-Zhu and Yuanzhi Li and Shean Wang and Lu Wang and Weizhu Chen},
booktitle={International Conference on Learning Representations},
year={2022},
url={https://openreview.net/forum?id=nZeVKeeFYf9}
}

@InProceedings{guo2017calibration,
  title = 	 {On Calibration of Modern Neural Networks},
  author =       {Chuan Guo and Geoff Pleiss and Yu Sun and Kilian Q. Weinberger},
  booktitle = 	 {Proceedings of the 34th International Conference on Machine Learning},
  pages = 	 {1321--1330},
  year = 	 {2017},
  editor = 	 {Precup, Doina and Teh, Yee Whye},
  volume = 	 {70},
  series = 	 {Proceedings of Machine Learning Research},
  month = 	 {06--11 Aug},
  publisher =    {PMLR},
  url = 	 {https://proceedings.mlr.press/v70/guo17a.html}
}

@article{gneiting2007scoring,
  author  = {Gneiting, Tilmann and Raftery, Adrian E.},
  title   = {Strictly Proper Scoring Rules, Prediction, and Estimation},
  journal = {Journal of the American Statistical Association},
  volume  = {102},
  number  = {477},
  pages   = {359--378},
  year    = {2007},
}

@inproceedings{vinyals2015pointer,
 author = {Vinyals, Oriol and Fortunato, Meire and Jaitly, Navdeep},
 booktitle = {Advances in Neural Information Processing Systems},
 editor = {C. Cortes and N. Lawrence and D. Lee and M. Sugiyama and R. Garnett},
 pages = {},
 publisher = {Curran Associates, Inc.},
 title = {Pointer Networks},
 url = {https://proceedings.neurips.cc/paper_files/paper/2015/file/29921001f2f04bd3baee84a12e98098f-Paper.pdf},
 volume = {28},
 year = {2015}
}

@inproceedings{
robinson2023mcq,
title={Leveraging Large Language Models for Multiple Choice Question Answering},
author={Joshua Robinson and David Wingate},
booktitle={The Eleventh International Conference on Learning Representations },
year={2023},
url={https://openreview.net/forum?id=yKbprarjc5B}
}

@inproceedings{
zheng2024selectors,
title={Large Language Models Are Not Robust Multiple Choice Selectors},
author={Chujie Zheng and Hao Zhou and Fandong Meng and Jie Zhou and Minlie Huang},
booktitle={The Twelfth International Conference on Learning Representations},
year={2024},
url={https://openreview.net/forum?id=shr9PXz7T0}
}

@inproceedings{piczak2015esc,
author = {Piczak, Karol J.},
title = {ESC: Dataset for Environmental Sound Classification},
year = {2015},
isbn = {9781450334594},
publisher = {Association for Computing Machinery},
address = {New York, NY, USA},
url = {https://doi.org/10.1145/2733373.2806390},
doi = {10.1145/2733373.2806390},
booktitle = {Proceedings of the 23rd ACM International Conference on Multimedia},
pages = {1015–1018},
numpages = {4},
location = {Brisbane, Australia},
series = {MM '15}
}

@INPROCEEDINGS{jeong2022cochlscene,
  author={Jeong, Il-Young and Park, Jeongsoo},
  booktitle={2022 Asia-Pacific Signal and Information Processing Association Annual Summit and Conference (APSIPA ASC)}, 
  title={CochlScene: Acquisition of acoustic scene data using crowdsourcing}, 
  year={2022},
  volume={},
  number={},
  pages={17-21},
  doi={10.23919/APSIPAASC55919.2022.9979822}}

@inproceedings{engel2017nsynth,
author = {Engel, Jesse and Resnick, Cinjon and Roberts, Adam and Dieleman, Sander and Norouzi, Mohammad and Eck, Douglas and Simonyan, Karen},
title = {Neural audio synthesis of musical notes with WaveNet autoencoders},
year = {2017},
publisher = {JMLR.org},
booktitle = {Proceedings of the 34th International Conference on Machine Learning - Volume 70},
pages = {1068–1077},
numpages = {10},
location = {Sydney, NSW, Australia},
series = {ICML'17}
}

@article{rashid2023nonspeech7k,
  author  = {Rashid, Muhammad Mamunur and Li, Guiqing and Du, Chengrui},
  title   = {{Nonspeech7k} Dataset: Classification and Analysis of Human Non-Speech Sound},
  journal = {IET Signal Processing},
  volume  = {17},
  number  = {6},
  pages   = {e12233},
  year    = {2023},
}

@inproceedings{poria2019meld,
    title = "{MELD}: A Multimodal Multi-Party Dataset for Emotion Recognition in Conversations",
    author = "Poria, Soujanya  and
      Hazarika, Devamanyu  and
      Majumder, Navonil  and
      Naik, Gautam  and
      Cambria, Erik  and
      Mihalcea, Rada",
    editor = "Korhonen, Anna  and
      Traum, David  and
      M{\`a}rquez, Llu{\'i}s",
    booktitle = "Proceedings of the 57th Annual Meeting of the {A}ssociation for {C}omputational {L}inguistics",
    month = jul,
    year = "2019",
    address = "Florence, Italy",
    publisher = "Association for Computational Linguistics",
    url = "https://aclanthology.org/P19-1050/",
    doi = "10.18653/v1/P19-1050",
    pages = "527--536"
}

@inproceedings{ardila2020cv,
    title = "Common Voice: A Massively-Multilingual Speech Corpus",
    author = "Ardila, Rosana  and
      Branson, Megan  and
      Davis, Kelly  and
      Kohler, Michael  and
      Meyer, Josh  and
      Henretty, Michael  and
      Morais, Reuben  and
      Saunders, Lindsay  and
      Tyers, Francis  and
      Weber, Gregor",
    editor = "Calzolari, Nicoletta  and
      B{\'e}chet, Fr{\'e}d{\'e}ric  and
      Blache, Philippe  and
      Choukri, Khalid  and
      Cieri, Christopher  and
      Declerck, Thierry  and
      Goggi, Sara  and
      Isahara, Hitoshi  and
      Maegaard, Bente  and
      Mariani, Joseph  and
      Mazo, H{\'e}l{\`e}ne  and
      Moreno, Asuncion  and
      Odijk, Jan  and
      Piperidis, Stelios",
    booktitle = "Proceedings of the Twelfth Language Resources and Evaluation Conference",
    month = may,
    year = "2020",
    address = "Marseille, France",
    publisher = "European Language Resources Association",
    url = "https://aclanthology.org/2020.lrec-1.520/",
    pages = "4218--4222",
    language = "eng",
    ISBN = "979-10-95546-34-4"
}

@INPROCEEDINGS{lipping2022clothoaqa,
  author={Lipping, Samuel and Sudarsanam, Parthasaarathy and Drossos, Konstantinos and Virtanen, Tuomas},
  booktitle={2022 30th European Signal Processing Conference (EUSIPCO)}, 
  title={Clotho-AQA: A Crowdsourced Dataset for Audio Question Answering}, 
  year={2022},
  volume={},
  number={},
  pages={1140-1144},
  doi={10.23919/EUSIPCO55093.2022.9909680}
}

@inproceedings{nagrani2017voxceleb,
  title     = {{VoxCeleb: A Large-Scale Speaker Identification Dataset}},
  author    = {Arsha Nagrani and Joon Son Chung and Andrew Zisserman},
  year      = {2017},
  booktitle = {{Interspeech 2017}},
  pages     = {2616--2620},
  doi       = {10.21437/Interspeech.2017-950},
  issn      = {2958-1796},
}

@inproceedings{li2025podsarc,
  title     = {{Leveraging Large Language Models for Sarcastic Speech Annotation in Sarcasm Detection}},
  author    = {Zhu Li and Yuqing Zhang and Xiyuan Gao and Shekhar Nayak and Matt Coler},
  year      = {2025},
  booktitle = {{Interspeech 2025}},
  pages     = {3973--3977},
  doi       = {10.21437/Interspeech.2025-2074},
  issn      = {2958-1796},
}

@inproceedings{muller2022itw,
  title     = {{Does Audio Deepfake Detection Generalize?}},
  author    = {Nicolas Müller and Pavel Czempin and Franziska Dieckmann and Adam Froghyar and Konstantin Böttinger},
  year      = {2022},
  booktitle = {{Interspeech 2022}},
  pages     = {2783--2787},
  doi       = {10.21437/Interspeech.2022-108},
  issn      = {2958-1796},
}

@inproceedings{mittag2021nisqa,
  title     = {{NISQA: A Deep CNN-Self-Attention Model for Multidimensional Speech Quality Prediction with Crowdsourced Datasets}},
  author    = {Gabriel Mittag and Babak Naderi and Assmaa Chehadi and Sebastian Möller},
  year      = {2021},
  booktitle = {{Interspeech 2021}},
  pages     = {2127--2131},
  doi       = {10.21437/Interspeech.2021-299},
  issn      = {2958-1796},
}

@inproceedings{cooper21_ssw,
  title     = {{How do Voices from Past Speech Synthesis Challenges Compare Today?}},
  author    = {Erica Cooper and Junichi Yamagishi},
  year      = {2021},
  booktitle = {{11th ISCA Speech Synthesis Workshop (SSW 11)}},
  pages     = {183--188},
  doi       = {10.21437/SSW.2021-32},
}

@INPROCEEDINGS{gemmeke2017audioset,
  author={Gemmeke, Jort F. and Ellis, Daniel P. W. and Freedman, Dylan and Jansen, Aren and Lawrence, Wade and Moore, R. Channing and Plakal, Manoj and Ritter, Marvin},
  booktitle={2017 IEEE International Conference on Acoustics, Speech and Signal Processing (ICASSP)}, 
  title={Audio Set: An ontology and human-labeled dataset for audio events}, 
  year={2017},
  volume={},
  number={},
  pages={776-780},
  doi={10.1109/ICASSP.2017.7952261}
}

@INPROCEEDINGS{panayotov2015librispeech,
  author={Panayotov, Vassil and Chen, Guoguo and Povey, Daniel and Khudanpur, Sanjeev},
  booktitle={2015 IEEE International Conference on Acoustics, Speech and Signal Processing (ICASSP)}, 
  title={Librispeech: An ASR corpus based on public domain audio books}, 
  year={2015},
  volume={},
  number={},
  pages={5206-5210},
  doi={10.1109/ICASSP.2015.7178964}
}

@INPROCEEDINGS{drossos2020clotho,
  author={Drossos, Konstantinos and Lipping, Samuel and Virtanen, Tuomas},
  booktitle={ICASSP 2020 - 2020 IEEE International Conference on Acoustics, Speech and Signal Processing (ICASSP)}, 
  title={Clotho: an Audio Captioning Dataset}, 
  year={2020},
  volume={},
  number={},
  pages={736-740},
  doi={10.1109/ICASSP40776.2020.9052990}
}

@INPROCEEDINGS{vedantam2015cider,
  author={Vedantam, Ramakrishna and Zitnick, C. Lawrence and Parikh, Devi},
  booktitle={2015 IEEE Conference on Computer Vision and Pattern Recognition (CVPR)}, 
  title={CIDEr: Consensus-based image description evaluation}, 
  year={2015},
  volume={},
  number={},
  pages={4566-4575},
  doi={10.1109/CVPR.2015.7299087}
}

@article{dhankhar2026drex,
  title   = {Towards Foundation Decision Models: {Drex}},
  author  = {Dhankhar, Nischay and Amantay, Alisher and Datbayev, Zhanibek and Akhmetov, Darkhan and
             Shah, Yash and Ubaidullayev, Nurmukhamed and Saparkhan, Raman and Baha, Dos and Saparov, Abulhair},
  journal = {arXiv preprint arXiv:2611.07854},
  year    = {2026}
}

@article{bellversoler2026asom,
  title   = {Audio System One Model: Typed Probabilistic Perception of Emotion in Speech},
  author  = {Bellver-Soler, Jaime and Mart{\'i}n-Fern{\'a}ndez, Iv{\'a}n and Guragain, Anmol and D'Haro, Luis Fernando},
  journal = {arXiv preprint arXiv:2610.22401},
  year    = {2026}
}

@article{geuter2026inner,
  title   = {Releasing the Inner {Jev}: A Simple Recipe for Open Decision Models},
  author  = {Geuter, Jonathan and Cheng, Andrew and Alvarez-Melis, David},
  journal = {arXiv preprint arXiv:2610.17205},
  year    = {2026}
}

@inproceedings{yang2022unimc,
    title = "Zero-Shot Learners for Natural Language Understanding via a Unified Multiple Choice Perspective",
    author = "Yang, Ping  and
      Wang, Junjie  and
      Gan, Ruyi  and
      Zhu, Xinyu  and
      Zhang, Lin  and
      Wu, Ziwei  and
      Gao, Xinyu  and
      Zhang, Jiaxing  and
      Sakai, Tetsuya",
    editor = "Goldberg, Yoav  and
      Kozareva, Zornitsa  and
      Zhang, Yue",
    booktitle = "Proceedings of the 2022 Conference on Empirical Methods in Natural Language Processing",
    month = dec,
    year = "2022",
    address = "Abu Dhabi, United Arab Emirates",
    publisher = "Association for Computational Linguistics",
    url = "https://aclanthology.org/2022.emnlp-main.474/",
    doi = "10.18653/v1/2022.emnlp-main.474",
    pages = "7042--7055"
}

@misc{wang2025jina,
      title={jina-reranker-v3: Last but Not Late Interaction for Document Reranking}, 
      author={Feng Wang and Yuqing Li and Han Xiao},
      year={2025},
      eprint={2509.25085},
      archivePrefix={arXiv},
      primaryClass={cs.CL},
      url={https://arxiv.org/abs/2509.25085}, 
}

@INPROCEEDINGS{elizalde2023clap,
  author={Elizalde, Benjamin and Deshmukh, Soham and Ismail, Mahmoud Al and Wang, Huaming},
  booktitle={ICASSP 2023 - 2023 IEEE International Conference on Acoustics, Speech and Signal Processing (ICASSP)}, 
  title={CLAP Learning Audio Concepts from Natural Language Supervision}, 
  year={2023},
  volume={},
  number={},
  pages={1-5},
  doi={10.1109/ICASSP49357.2023.10095889}}

@INPROCEEDINGS{goyal2017vqa,
  author={Goyal, Yash and Khot, Tejas and Summers-Stay, Douglas and Batra, Dhruv and Parikh, Devi},
  booktitle={2017 IEEE Conference on Computer Vision and Pattern Recognition (CVPR)}, 
  title={Making the V in VQA Matter: Elevating the Role of Image Understanding in Visual Question Answering}, 
  year={2017},
  volume={},
  number={},
  pages={6325-6334},
  doi={10.1109/CVPR.2017.670}}

@inproceedings{kuan2024understanding,
  title     = {{Understanding Sounds, Missing the Questions: The Challenge of Object Hallucination in Large Audio-Language Models}},
  author    = {Chun-Yi Kuan and Wei-Ping Huang and Hung-yi Lee},
  year      = {2024},
  booktitle = {{Interspeech 2024}},
  pages     = {4144--4148},
  doi       = {10.21437/Interspeech.2024-1076},
  issn      = {2958-1796},
}

@inproceedings{
tang2024salmonn,
title={{SALMONN}: Towards Generic Hearing Abilities for Large Language Models},
author={Changli Tang and Wenyi Yu and Guangzhi Sun and Xianzhao Chen and Tian Tan and Wei Li and Lu Lu and Zejun MA and Chao Zhang},
booktitle={The Twelfth International Conference on Learning Representations},
year={2024},
url={https://openreview.net/forum?id=14rn7HpKVk}
}

@inproceedings{hsiao2025forgetting,
  title     = {{Analyzing Mitigation Strategies for Catastrophic Forgetting in End-to-End Training of Spoken Language Models}},
  author    = {Chi-Yuan Hsiao and Ke-Han Lu and Kai-Wei Chang and Chih-Kai Yang and Wei-Chih Chen and Hung-yi Lee},
  year      = {2025},
  booktitle = {{Interspeech 2025}},
  pages     = {3234--3238},
  doi       = {10.21437/Interspeech.2025-409},
  issn      = {2958-1796},
}

@inproceedings{radford2023whisper,
  title = {Robust Speech Recognition via Large-Scale Weak Supervision},
  author = {Radford, Alec and Kim, Jong Wook and Xu, Tao and Brockman, Greg and McLeavey, Christine and Sutskever, Ilya},
  booktitle = {Proceedings of the 40th International Conference on Machine Learning (ICML)},
  pages = {28492--28518},
  year = {2023}
}

\appendix
\section{Prompts and serialisation}
\label{app:prompts}
Both readouts see the same question text inside the backbone's chat template.
The \jh{} lists \choice{} options as ``(k) text''; \optio{} writes each option on its own line followed by \opt{}, and adds a task line.
Examples (a CochlScene question shown with 4 of its 13 options, a Clotho-AQA question and NISQA overall quality) are in Table~\ref{tab:prompts}.

\begin{table}[htbp]
\centering\scriptsize
\caption{Prompts of the two readouts (inside the chat template).}
\label{tab:prompts}
\begin{tabular}{@{}p{0.47\linewidth}p{0.47\linewidth}@{}}
\toprule
\jh{} & \optio{} \\
\midrule
\begin{minipage}[t]{\linewidth}\ttfamily Question: In which acoustic scene was this audio recorded?\\
Options:\\ (0) inside a bus\\ (1) a cafe\\ (2) inside a car\\ (3) a crowded indoor space\\
Select the single best option.\end{minipage} &
\begin{minipage}[t]{\linewidth}\ttfamily Question: In which acoustic scene was this audio recorded?\\
Task: choice\\ Options:\\ \#0: inside a bus [OPT]\\ \#1: a cafe [OPT]\\ \#2: inside a car [OPT]\\
\#3: a crowded indoor space [OPT]\\ Select the single best option.\end{minipage} \\
\midrule
\begin{minipage}[t]{\linewidth}\ttfamily Question: Is someone using a logging machine?\\
Answer true or false (true means: the answer is yes).\end{minipage} &
\begin{minipage}[t]{\linewidth}\ttfamily Question: Is someone using a logging machine?\\ Task: noul\\
Options:\\ \#0: no [OPT]\\ \#1: yes [OPT]\\ Answer no or yes (yes means: the answer is yes).\end{minipage} \\
\midrule
\begin{minipage}[t]{\linewidth}\ttfamily Question: How would you rate the overall quality of the speech in this
recording?\\ Rate on an ordinal scale from 0 to 4, where 0 = bad, 1 = poor, 2 = fair, 3 = good, 4 = excellent.\end{minipage} &
\begin{minipage}[t]{\linewidth}\ttfamily Question: How would you rate the overall quality of the speech in this
recording?\\ Task: score\\ Options:\\ \#0: bad [OPT]\\ \#1: poor [OPT]\\ \#2: fair [OPT]\\ \#3: good [OPT]\\
\#4: excellent [OPT]\\ Rate on an ordinal scale from 0 to 4.\end{minipage} \\
\bottomrule
\end{tabular}
\end{table}
\choice{} options are shuffled for every training example, and the target follows the permutation.

\paragraph{Zero-shot and LM-head answers.}
For the zero-shot baselines and for Figure~\ref{fig:gen}, a held-out question is asked with the same system prompt and options labelled A, B, C, \dots:
\texttt{\{question\}\textbackslash nOptions:\textbackslash nA. \{option 1\}\textbackslash nB. \{option 2\}\dots\textbackslash nAnswer with the letter of the correct option only.}
The answer is the option letter with the highest next-token logit at the start of the assistant turn, in one forward pass.

\section{Reimplementation choices}
\label{app:replication}
The Qwen-Audio-Jev paper gives no training data, training recipe, prompts or training hyperparameters, and its base model is not public.
Table~\ref{tab:replication} lists what we chose where the paper does not report a setting or could not be followed.
Every choice is applied identically to both readouts.
Qwen-Audio-Jev does not list its training data; it reports test results on 18 dataset--task configurations and names datasets such as MELD and VoxCeleb as sources of supervision.\footnote{A later version of the report evaluates on 32 dataset--task configurations, adding further datasets.}
We therefore train on the training splits of the datasets it evaluates on (MMAU, MMSU and MMAR have none and are evaluation-only), with the deviations listed in Table~\ref{tab:replication}.

\begin{table}[htbp]
\centering\footnotesize
\caption{Where our reimplementation departs from Qwen-Audio-Jev~\citep{qaj2026} or fills a setting it does not report.
Settings the paper specifies and we follow (readout position, losses and their weights, \choice{} permutation, RLCD estimator) are not listed.}
\label{tab:replication}
\begin{tabular}{@{}p{0.2\linewidth}p{0.29\linewidth}p{0.45\linewidth}@{}}
\toprule
Topic & Paper & Ours \\
\midrule
Backbone & Qwen-Audio-3.1-ASR-Flash-Next (MoE, not public), full fine-tuning & Qwen2-Audio-7B-Instruct, full fine-tuning (embeddings and LM head frozen); Qwen3-Omni-30B-A3B-Instruct thinker, LoRA $r = 16$, $\alpha = 32$ on the decoder attention and the audio encoder's attention (query, key, value), plus the audio projector (experts and router frozen, so no load-balancing term) \\
Prompt & contents specified, template not given & Appendix~\ref{app:prompts}; system prompt ``You are a helpful assistant.'', audio before text \\
\jh{} conditioning & affine heads & $W(h-\mu)/\sigma + b$ with fixed $\mu, \sigma$ from training data (the same function family, better conditioned), zero initialisation \\
\score{} targets & not given for continuous scores (e.g.\ MOS) & two-hot over adjacent levels (expected level preserved) \\
\noul{} soft targets & allowed & Clotho-AQA: fraction of annotators answering \emph{yes}; evaluated on the majority \\
Mixture weights & not reported & per-dataset weights giving 5.7--9.4k examples per dataset per epoch (NISQA 16.5k) \\
Optimisation & not reported & Qwen2-Audio: AdamW with bf16 weights and stochastic rounding, lr $3\cdot10^{-6}$ (head $10^{-4}$), batch 8; Qwen3-Omni: lr $10^{-4}$ (head $10^{-4}$), batch 8; both 12k steps, 300 warm-up steps, cosine decay \\
Regularisation against forgetting & not reported & decoupled L2-SP anchoring, Eq.~\eqref{eq:anchor}; see below \\
RLCD & estimator, $M = 32$, $\epsilon = 0.05$, $\lambda = 0.25$ for \score{}; no learning rate, steps or data & the same, with hard outcomes on the SFT mixture, 3k steps; lr $3\cdot10^{-7}$ (Qwen2-Audio) or $10^{-5}$ (Qwen3-Omni), head $10^{-5}$ \\
Selection & not reported & mean validation score every 2k steps (500 in RLCD): accuracy for \choice{} and \noul{}, Pearson $\times 100$ for \score{} \\
Data & DiDiSpeech gender & unavailable; replaced by Common Voice 11 zh-CN gender (CC0) \\
Splits & not reported & official splits where they exist; otherwise held out by user (CochlScene validation), speaker (In-the-Wild) or episode (PodSarc); VoxCeleb1 training pairs: 80k balanced pairs (40k random, 40k with 80\,\% of the negatives gender-matched) from the dev speakers \\
Audio & not reported & 16\,kHz mono, at most 30\,s (VoxCeleb1: first 15\,s of each recording) \\
\bottomrule
\end{tabular}
\end{table}

\paragraph{Why we anchor.}
Qwen-Audio-Jev reports accuracy on MMAU, MMSU and MMAR only for its fine-tuned model, not for its base model, and no regularisation, so its results do not show whether, or how much, its training reduced the base model's general ability.
Following its recipe without anchoring, our models fell well below zero-shot on the held-out benchmarks: on MMAU / MMSU / MMAR by 8.0 / 3.7 / 9.9 points on Qwen2-Audio (9.1 / 5.5 / 10.1 with a second seed) and by 5.9 / 5.5 / 15.6 on Qwen3-Omni (Table~\ref{tab:lambda}).
Some measure against forgetting was therefore needed; we chose L2-SP~\citep{li2018l2sp} because it is standard, has one parameter, and leaves the data and losses unchanged.
The anchor strength $\lambda$ trades in-domain accuracy against general ability.
We chose it from a small grid (Qwen2-Audio: 100, 300 and 1{,}000 for both readouts; Qwen3-Omni: $\{30, 100\}$ for the \jh{}), looking at in-domain validation accuracy and at MMAU, MMSU and MMAR accuracy logged during training, with one rule: take the largest value at which the model still learns speaker verification (VoxCeleb1-O), the first task to fail as $\lambda$ grows.
On Qwen3-Omni we applied the rule to the \jh{} only and used the same value for \optio{} without tuning it, so any advantage from tuning goes to the \jh{}.
Table~\ref{tab:lambda} reports the values, including each readout at the other's value on Qwen2-Audio.

\begin{table}[htbp]
\centering\footnotesize
\caption{Anchor strength (SFT, original recipe, test sets).
\emph{No anchor}: the recipe of Qwen-Audio-Jev as published, a reference rather than part of the sweep.
\choice: mean accuracy over CochlScene, NSynth, NonSpeech7k and MELD; \score: mean Pearson $r$ over the six rating sets.
Held-out: accuracy and, in brackets, the difference from the same backbone answering zero-shot. $^\dagger$: the value used in the paper (the largest at which speaker verification still learns, per readout); bold: the best anchored value of each readout and backbone.
On Qwen3-Omni, $\lambda$ was chosen on the \jh{} and used unchanged for \optio{}.
We also trained the \jh{} at $\lambda = 10{,}000$ on Qwen2-Audio (\choice{} 70.1, EER 35.9), not shown.}
\label{tab:lambda}
\resizebox{\linewidth}{!}{%
\begin{tabular}{@{}llrcccccc@{}}
\toprule
Backbone & Readout & $\lambda$ & \choice{} $\uparrow$ & VoxCeleb1-O EER $\downarrow$ & \score{} $r$ $\uparrow$ & MMAU $\uparrow$ & MMSU $\uparrow$ & MMAR $\uparrow$ \\
\midrule
Qwen2-Audio & \jh{} & 0 (no anchor) & 76.7 & 11.1 & 0.835 & 54.2 ($-$8.0) & 51.00 ($-$3.7) & 40.0 ($-$9.9) \\
\cmidrule(l){2-9}
 & \jh{} & 100$^\dagger$ & \textbf{76.7} & \textbf{10.0} & \textbf{0.834} & 62.2 (0.0) & 55.32 (+0.6) & 44.8 ($-$5.1) \\
 &  & 300 & 76.3 & 28.9 & 0.801 & 66.2 (+4.0) & 59.12 (+4.4) & 47.6 ($-$2.3) \\
 &  & 1{,}000 & 75.9 & 31.1 & 0.723 & \textbf{67.0} (+4.8) & \textbf{59.76} (+5.0) & \textbf{49.8} ($-$0.1) \\
 & \optio{} & 100 & \textbf{77.8} & \textbf{11.8} & \textbf{0.818} & 63.5 (+1.3) & 55.14 (+0.4) & \textbf{47.3} ($-$2.6) \\
 &  & 300$^\dagger$ & 77.6 & 12.0 & 0.800 & \textbf{66.5} (+4.3) & 57.06 (+2.3) & 45.1 ($-$4.8) \\
 &  & 1{,}000 & 76.5 & 29.8 & 0.748 & 65.6 (+3.4) & \textbf{57.78} (+3.0) & 45.4 ($-$4.5) \\
\midrule
Qwen3-Omni & \jh{} & 0 (no anchor) & 74.6 & 8.1 & 0.850 & 71.8 ($-$5.9) & 66.32 ($-$5.5) & 55.9 ($-$15.6) \\
\cmidrule(l){2-9}
 & \jh{} & 30$^\dagger$ & \textbf{73.4} & \textbf{8.2} & \textbf{0.813} & \textbf{77.3} ($-$0.4) & \textbf{72.10} (+0.3) & 69.4 ($-$2.1) \\
 &  & 100 & 69.8 & 10.7 & 0.763 & 76.1 ($-$1.6) & 72.02 (+0.2) & \textbf{70.2} ($-$1.3) \\
 & \optio{} & 30$^\dagger$ & 73.6 & 8.1 & 0.818 & 76.8 ($-$0.9) & 72.36 (+0.6) & 64.1 ($-$7.4) \\
\bottomrule
\end{tabular}}
\end{table}
Larger $\lambda$ costs in-domain accuracy and, for the \jh{}, keeps more held-out ability up to 1{,}000; for \optio{}, MMAU and MMSU gain from 100 to 300 while MMAR drops by 2.2.
Speaker verification is the first task to stop learning as $\lambda$ grows (VoxCeleb1-O EER near 30 from $\lambda = 300$ for the \jh{} and from 1{,}000 for \optio{}).
On Qwen2-Audio the chosen values are the largest at which speaker verification still learns: 100 for the \jh{} (EER 28.9 at 300) and 300 for \optio{} (EER 12.0).
At $\lambda = 300$ the \jh{} keeps more MMSU and MMAR ability than \optio{} (MMAU / MMSU / MMAR 66.2 / 59.12 / 47.6 vs 66.5 / 57.06 / 45.1) but no longer learns speaker verification.
At $\lambda = 100$ \optio{} learns the in-domain sets as well as at 300, but after RLCD the model shows two problems: RLCD no longer lowers its \choice{} ECE (7.6 $\to$ 9.2), and its LM head answers the held-out benchmarks with a strong bias to the first option letter (\emph{A} in 76--78\,\% of answers against 26--40\,\% gold; MMAU / MMSU / MMAR 48.9 / 41.30 / 33.7, against 63.8 / 55.52 / 45.3 at 300).
On Qwen3-Omni, $\lambda = 100$ cost 3.6 points of \choice{} accuracy and 2.5 points of EER against $\lambda = 30$ with no consistent held-out gain, so we kept 30.
The ranking of the two readouts on the option-count tests does not depend on $\lambda$: the \jh{} has no trained rows beyond 13 options at any value.

\FloatBarrier
\section{Design questions}
\label{app:design}
Each subsection answers one design question with the runs we trained for it.
Every row is a single run, so differences of 1--2 points are within the run-to-run spread (\S\ref{q:seed}).
Rows are SFT runs with the original recipe and the anchor strength of the final models, unless the subsection says otherwise.
Two settings differ from the final models throughout: \optio{} uses maps of rank 512, the rank of our first runs (the final models use none on Qwen2-Audio and rank 64 on Qwen3-Omni; Appendix~\ref{app:rank}), and the \optio{} runs on Qwen2-Audio in \S\ref{q:layout}--\ref{q:desc} use $\lambda = 100$, as they predate our choice of 300.
Columns: \choice{} mean accuracy / ECE; \noul{} mean EER, with VoxCeleb1-O in brackets; \score{} mean Pearson $r$; MMAU / MMSU / MMAR accuracy (zero-shot: Qwen2-Audio 62.2 / 54.74 / 49.9, Qwen3-Omni 77.7 / 71.78 / 71.5).
Bold: the best value in each block of rows.
Table~\ref{tab:design} summarises the questions and their answers.

\begin{table}[htbp]
\centering\footnotesize
\caption{Design questions answered by the runs in Appendix~\ref{app:design}.
\opt{}: the token after each option whose state \optio{} scores; $A$, $B$: its optional maps (Eq.~\ref{eq:optiomap}).
Single seed each; held-out: MMAU, MMSU and MMAR.}
\label{tab:design}
\begin{tabularx}{\linewidth}{@{}>{\raggedright\arraybackslash}p{0.13\linewidth}>{\raggedright\arraybackslash}X>{\raggedright\arraybackslash}p{0.3\linewidth}l@{}}
\toprule
Part & Question & Answer & \S \\
\midrule
Prompt & List all option texts first and all \opt{} tokens after them, or put each \opt{} token right after its option? & Each \opt{} after its option: same in-domain, +2--3 held-out on Qwen2-Audio & \ref{q:layout} \\
\addlinespace[3pt]
\optio{} readout & Represent an option by the state of its \opt{} token alone, or add the mean state of the option's text tokens? & \opt{} state alone: same in-domain, up to 1.9 higher held-out & \ref{q:span} \\
\optio{} readout & Start the optional maps at zero ($A = 0$, as LoRA does) or as the map-free readout ($A = c\,B$)? & As the map-free readout: both maps learn from the first step; speaker verification learns much earlier & \ref{q:init} \\
\addlinespace[3pt]
Training data & Replace the short option labels by sentence descriptions in half of the \choice{} training examples? & No clear gain: small held-out changes either way, no in-domain gain & \ref{q:desc} \\
Training data & Augmented recipe: are both changes (off-question options, option rewording) needed? & Off-question options do most of the question-probe fix & \ref{q:recipe} \\
Training data & Show each \choice{} training question with a random number of its options (2 to all) instead of all of them? & No: no held-out gain, lower in-domain accuracy & \ref{q:nvar} \\
\addlinespace[3pt]
RLCD & Also reword the options during the RLCD stage? & No consistent gain & \ref{q:rlpara} \\
RLCD & Which learning rate for the RLCD stage? & A lower backbone rate than SFT, best for both readouts & \ref{q:rllr} \\
RLCD & Reward against soft labels (annotator agreement) instead of 0/1 outcomes? & Same means; better calibrated on ambiguous Clotho-AQA questions, worse on unanimous ones & \ref{q:soft} \\
RLCD & Calibrate with post-hoc temperature scaling instead? & Not for a general model (one temperature per decision type does not transfer); recommended when fine-tuning for one task, with that task's temperature & \ref{q:temp} \\
\addlinespace[3pt]
Backbone anchor & Anchor only the language model, leaving the audio encoder free? & The same trade-off, not a better one & \ref{q:lmonly} \\
\addlinespace[3pt]
Training & Can held-out ability be kept without anchoring the backbone, by freezing it or by starting the \jh{} at the backbone's zero-shot answers? & No: frozen, in-domain accuracy stays at 61\,\%; trained, the backbone forgets whatever the head's start & \ref{q:frozen} \\
Training & Does training for longer help? & No: twice as long gives +0.5 validation accuracy, lower held-out & \ref{q:steps} \\
\addlinespace[3pt]
Evaluation & How much do results vary between training seeds? & Means: std $\le$ 1.1 points (3 seeds); held-out readout gaps of 4--5 points exceed it & \ref{q:seed} \\
\midrule
Backbone anchor & Which anchor strength $\lambda$? & Per readout, the largest at which speaker verification still learns & Tab.~\ref{tab:lambda} \\
\addlinespace[3pt]
\optio{} readout & Use the optional maps, and of which rank $r$? & None on Qwen2-Audio, $r = 64$ on Qwen3-Omni & App.~\ref{app:rank} \\
\bottomrule
\end{tabularx}
\end{table}

\newcommand{\dqhead}{%
\toprule
 & \choice{} acc$\uparrow$/ECE$\downarrow$ & \noul{} EER$\downarrow$ (Vox.) & \score{} $r\uparrow$ & MMAU$\uparrow$ & MMSU$\uparrow$ & MMAR$\uparrow$ \\
\midrule}

\subsection{Prompt layout: list all option texts first and all \opt{} tokens after them, or put each \opt{} token right after its option?}
\label{q:layout}
\textbf{Each \opt{} token right after its option.}
Our first layout (\emph{grouped}) listed all option texts and then all \opt{} tokens, each bound to its option by an index.
Putting each \opt{} token right after its option (\emph{inline}, \S\ref{sec:readouts}) gives the same in-domain results and is 2--3 points better on every held-out benchmark on Qwen2-Audio.
On Qwen3-Omni neither layout is consistently better.
\begin{center}\footnotesize
\resizebox{\linewidth}{!}{\begin{tabular}{@{}lcccccc@{}}
\dqhead
\multicolumn{7}{@{}l}{\emph{Qwen2-Audio, \optio{}}} \\
grouped & 81.8 / 8.2 & 16.81 (\textbf{11.5}) & 0.82 & 58.1 & 50.72 & 44.2 \\
inline & \textbf{82.0} / \textbf{7.7} & \textbf{16.65} (11.8) & \textbf{0.83} & \textbf{60.3} & \textbf{53.26} & \textbf{46.9} \\
\multicolumn{7}{@{}l}{\emph{Qwen3-Omni, \optio{} (off-question options)}} \\
grouped & \textbf{78.8} / \textbf{4.8} & 12.74 (8.5) & \textbf{0.82} & 74.2 & \textbf{72.56} & \textbf{65.7} \\
inline & 78.2 / 5.2 & 12.74 (\textbf{7.7}) & 0.81 & \textbf{75.6} & 72.44 & 65.0 \\
\bottomrule
\end{tabular}}
\end{center}

\subsection{\optio{} readout: represent an option by the state of its \opt{} token alone, or add the mean state of the option's text tokens?}
\label{q:span}
\textbf{The \opt{} token alone.}
Adding the mean state of the option's text tokens leaves in-domain results level and lowers held-out accuracy by up to 1.9 points (Qwen2-Audio, grouped layout).
The \opt{} token already attends to the whole option, so it is enough.
\begin{center}\footnotesize
\resizebox{\linewidth}{!}{\begin{tabular}{@{}lcccccc@{}}
\dqhead
\opt{} state & \textbf{81.8} / 8.2 & 16.81 (11.5) & 0.82 & \textbf{58.1} & \textbf{50.72} & \textbf{44.2} \\
\opt{} + mean of option text & 81.7 / \textbf{7.6} & \textbf{15.56} (\textbf{10.7}) & 0.82 & 56.4 & 50.70 & 42.3 \\
\bottomrule
\end{tabular}}
\end{center}

\subsection{\optio{} readout: start the optional maps at zero ($A = 0$) or as the map-free readout ($A = c\,B$)?}
\label{q:init}
\textbf{As the map-free readout, so that both maps learn from the first step.}
Starting $A$ at zero, as LoRA does~\citep{hu2022lora}, makes every score 0 at first, and $B$ receives no gradient until $A$ has grown, so the readout has to learn $A$ before the backbone gets any signal about the options.
With $A = c\,B$ ($B$ with $\mathcal{N}(0, 1/d)$ entries, $c = 0.1$), a random $B$ approximately preserves dot products, so the readout starts as a scaled-down version of the map-free readout (Eq.~\ref{eq:optio}) and both maps learn from the first step.
Final results are close, but with $A = 0$ speaker verification learns much later: at step 6{,}000 the VoxCeleb1-O EER is 34.3 with $A = 0$ and 15.2 with $A = c\,B$, and it ends at 13.6 vs 11.5 (Qwen2-Audio, grouped layout).
Without maps ($r = 0$) the question does not arise.

\subsection{Training data: replace the short option labels by sentence descriptions in half of the \choice{} training examples?}
\label{q:desc}
\textbf{No clear gain for either readout.}
The options of MMAU, MMSU and MMAR are long sentences, so we replaced the \choice{} options of half the training examples by sentence descriptions of the same labels (Qwen2-Audio; \optio{} grouped).
\optio{} does not improve anywhere and loses 2.2 points on MMSU.
The \jh{} gains 1.5 and 1.7 points on MMSU and MMAR but gets worse at speaker verification.
We keep the same training data for both readouts.
\begin{center}\footnotesize
\resizebox{\linewidth}{!}{\begin{tabular}{@{}lcccccc@{}}
\dqhead
\multicolumn{7}{@{}l}{\emph{\jh{}}} \\
original data & \textbf{81.1} / 9.1 & \textbf{16.74} (\textbf{10.0}) & \textbf{0.83} & 62.2 & 55.32 & 44.8 \\
+ descriptions & 81.0 / \textbf{8.3} & 17.60 (13.1) & 0.82 & \textbf{62.3} & \textbf{56.84} & \textbf{46.5} \\
\multicolumn{7}{@{}l}{\emph{\optio{}}} \\
original data & 81.8 / 8.2 & \textbf{16.81} (11.5) & 0.82 & \textbf{58.1} & \textbf{50.72} & \textbf{44.2} \\
+ descriptions & \textbf{81.9} / \textbf{7.8} & 16.89 (\textbf{11.3}) & 0.82 & 57.7 & 48.54 & 43.3 \\
\bottomrule
\end{tabular}}
\end{center}

\subsection{Training data: are both changes of the augmented recipe (off-question options, option rewording) needed?}
\label{q:recipe}
\textbf{Off-question options do most of the work; rewording mainly helps when options are reworded.}
The table shows the off-question probe of \S\ref{sec:robust}: three options that describe the speaker or the sound are added to each MELD emotion question, and we report the change in accuracy and, in brackets, how often the answer is one of the added options.
Off-question options alone remove most of the effect, except for the \jh{} on Qwen3-Omni, where they remove about half.
Adding rewording moves the probe by up to 6 points either way, and makes the answers less sensitive to reworded options (\S\ref{sec:robust}).
Neither change affects in-domain accuracy.
These are development runs, so the values differ from those of the final models (Table~\ref{tab:robust}).
\begin{center}\footnotesize
\begin{tabular}{@{}llccc@{}}
\toprule
 & & original & + off-question & + off-question + rewording \\
\midrule
Qwen2-Audio & \jh{} & $-$13.7 (28.0) & \textbf{$-$0.1} (\textbf{1.5}) & $-$2.3 (3.9) \\
 & \optio{} & $-$40.3 (69.0) & \textbf{$-$5.4} (\textbf{12.8}) & $-$9.5 (19.3) \\
Qwen3-Omni & \jh{} & $-$20.9 (36.0) & $-$11.1 (19.4) & \textbf{$-$5.5} (\textbf{9.7}) \\
 & \optio{} & $-$14.1 (26.3) & \textbf{$-$1.7} (\textbf{4.1}) & $-$2.2 (6.8) \\
\bottomrule
\end{tabular}
\end{center}

\subsection{RLCD: also reword the options during the RLCD stage?}
\label{q:rlpara}
\textbf{No.} Rewording the options during RLCD as well (\optio{}, after the augmented SFT) leaves in-domain accuracy within 0.2 points.
It improves \choice{} calibration on Qwen3-Omni but not on Qwen2-Audio.
\begin{center}\footnotesize
\resizebox{\linewidth}{!}{\begin{tabular}{@{}lcccccc@{}}
\dqhead
\multicolumn{7}{@{}l}{\emph{Qwen2-Audio, \optio{}}} \\
RLCD & \textbf{81.8} / \textbf{5.2} & \textbf{16.47} (12.1) & 0.81 & \textbf{65.2} & 57.26 & 49.4 \\
RLCD + rewording & 81.6 / 5.4 & 16.53 (12.1) & 0.81 & 64.7 & \textbf{57.40} & \textbf{49.5} \\
\multicolumn{7}{@{}l}{\emph{Qwen3-Omni, \optio{}}} \\
RLCD & 78.8 / 3.1 & 12.81 (8.7) & 0.81 & \textbf{75.0} & \textbf{73.08} & \textbf{65.7} \\
RLCD + rewording & 78.8 / \textbf{2.4} & \textbf{12.35} (\textbf{8.4}) & 0.81 & 74.0 & 72.78 & 65.3 \\
\bottomrule
\end{tabular}}
\end{center}

\subsection{RLCD: which learning rate?}
\label{q:rllr}
\textbf{A lower backbone rate than our first one, for both readouts.}
With our first RLCD learning rates, \optio{} ended slightly below its own SFT model on \choice{} accuracy (Qwen2-Audio).
We tried lowering the head rate and, separately, the backbone rate.
The lower backbone rate gives both readouts their best \choice{} accuracy, so we use it.
\begin{center}\footnotesize
\begin{tabular}{@{}lccc@{}}
\toprule
\choice{} acc / ECE & first rates & lower head rate & lower backbone rate \\
\midrule
\jh{} & 80.9 / 7.6 & 80.9 / 7.3 & \textbf{81.1} / \textbf{7.0} \\
\optio{} & 81.2 / \textbf{4.2} & 81.6 / 5.6 & \textbf{81.9} / 5.6 \\
\bottomrule
\end{tabular}
\end{center}

\subsection{RLCD: reward against soft labels (annotator agreement) instead of 0/1 outcomes?}
\label{q:soft}
\textbf{Not on average, but soft labels help where annotators disagree.}
RLCD rewards each sampled answer against the correct outcome, which Qwen-Audio-Jev takes as 0 or 1.
Clotho-AQA also gives the share of annotators who answered yes, so we tried rewarding against that share instead.
For both readouts, mean accuracy and EER change by at most 0.3 points.
What changes is the confidence on Clotho-AQA: \optio{} stays uncertain on the questions where annotators disagreed, so it is better calibrated over all questions (ECE 1.4 vs 8.1), but it is also less confident than it should be on the questions where they all agreed (ECE 7.6 vs 1.7).
Where soft labels exist they are probably the better choice; we keep the 0/1 outcomes of Qwen-Audio-Jev.

\subsection{Calibration: post-hoc temperature scaling instead of, or after, RLCD?}
\label{q:temp}
\textbf{Only when a model is used for one task with labelled data.}
Temperature scaling~\citep{guo2017calibration} divides the logits by one fitted value $T$: it changes the confidence, never the answer.
A released model can carry only one $T$ per decision type, and one value does not fit all tasks: on Qwen2-Audio, a \noul{} temperature fitted on all validation data makes the RLCD models worse calibrated on held-out validation data (ECE 8.7 $\to$ 12.7 for the \jh{}, 8.8 $\to$ 11.6 for \optio{}), because the yes/no sets need different temperatures.
One $T$ per dataset, fitted on that dataset, does help on Qwen2-Audio (mean \choice{} ECE 7.0 $\to$ 3.3 for the \jh{}, 6.1 $\to$ 2.3 for \optio{}), and changes little on Qwen3-Omni, where the fitted values stay close to 1 after RLCD.
We therefore release the models without a temperature, and recommend fitting one on a task's validation data when a model is used for that task only.

\subsection{Training data: show each \choice{} training question with a random number of its options (2 to all) instead of all of them?}
\label{q:nvar}
\textbf{No.} We trained a \jh{} with the correct option plus a random number of the others in each \choice{} example, so that it cannot recognise the task by its number of options (both backbones, without the backbone anchor).
Held-out accuracy changes little (at most $+$2.1 points), in-domain \choice{} accuracy drops by 1.3--1.5 points, and on Qwen2-Audio speaker verification no longer learns.
It also cannot help with more options than seen in training: the head rows past 13 stay untrained.

\subsection{Backbone anchor: anchor only the language model, leaving the audio encoder free?}
\label{q:lmonly}
\textbf{It makes little difference.}
Anchoring only the language model gives other points on the same trade-off between in-domain and held-out accuracy, not a better one (\jh{}, Qwen2-Audio): with $\lambda = 300$ it is close to the whole-backbone anchor, and with $10^3$ it keeps more held-out ability but speaker verification degrades.
\begin{center}\footnotesize
\resizebox{\linewidth}{!}{\begin{tabular}{@{}lcccccc@{}}
\dqhead
whole backbone, $\lambda = 100$ & \textbf{81.1} / 9.1 & 16.74 (\textbf{10.0}) & \textbf{0.83} & 62.2 & 55.32 & 44.8 \\
language model only, $\lambda = 300$ & 80.6 / 9.1 & \textbf{16.25} (11.3) & 0.82 & 62.2 & 56.66 & 44.9 \\
language model only, $\lambda = 10^3$ & 79.9 / \textbf{8.5} & 17.08 (14.6) & 0.82 & \textbf{63.8} & \textbf{57.02} & \textbf{46.6} \\
\bottomrule
\end{tabular}}
\end{center}

\subsection{Training: can the held-out ability be kept without anchoring the backbone, by changing only the head?}
\label{q:frozen}
\textbf{No: the ability is lost in the backbone, so the backbone itself must be anchored.}
Fine-tuning with the Qwen-Audio-Jev recipe costs held-out accuracy (\S\ref{sec:sft}).
Before adding the anchor, we tried two ways to avoid this through the \jh{} alone (Qwen2-Audio): freezing the backbone and training only the head, and starting the head at the backbone's zero-shot answers (a \emph{verbaliser}: each head row is the LM-head row of the token that answers that option), optionally with a penalty that keeps the head near that start.
With a frozen backbone, the head reaches only 60.6\,\% \choice{} accuracy.
With full fine-tuning, the verbaliser start and the head penalty leave held-out accuracy far below zero-shot, close to the plain run, because the forgetting happens in the backbone.
Only anchoring the backbone (last row) keeps held-out ability at full in-domain accuracy.
\begin{center}\footnotesize
\resizebox{\linewidth}{!}{\begin{tabular}{@{}lcccccc@{}}
\dqhead
frozen backbone & 60.6 / 12.1 & 27.04 (41.7) & 0.52 & 53.4 & 43.92 & 39.4 \\
frozen, verbaliser + head penalty & 60.5 / 11.8 & 27.93 (41.8) & 0.49 & 57.3 & 48.46 & 41.3 \\
full FT (plain) & 81.1 / -- & 17.68 (11.1) & \textbf{0.83} & 54.2 & 51.00 & 40.0 \\
full FT, verbaliser & \textbf{81.4} / \textbf{8.7} & 17.33 (14.2) & \textbf{0.83} & 52.8 & 49.24 & 43.2 \\
full FT, verbaliser + head penalty & 81.3 / 8.8 & 16.77 (10.5) & \textbf{0.83} & 55.5 & 50.82 & 41.0 \\
full FT, backbone anchor & 81.1 / 9.1 & \textbf{16.74} (\textbf{10.0}) & \textbf{0.83} & \textbf{62.2} & \textbf{55.32} & \textbf{44.8} \\
\bottomrule
\end{tabular}}
\end{center}

\subsection{Training: does training for longer help?}
\label{q:steps}
\textbf{No.} Training twice as long (\jh{}, Qwen2-Audio, without the anchor) raises validation accuracy by only 0.5 points, leaves test \choice{} accuracy unchanged, and lowers held-out accuracy (MMAU / MMSU / MMAR $-$1.8 / $-$4.0 / $-$1.0).

\subsection{Evaluation: how much do results vary between training seeds?}
\label{q:seed}
\textbf{Little for the means; the held-out gaps between the readouts are larger than the spread.}
We trained every final model twice more with other seeds (Table~\ref{tab:seeds}; the main tables show the first run).
The standard deviation over the three seeds is at most 1.1 points of mean \choice{} accuracy, 0.6 points of mean \noul{} EER, 0.013 of mean \score{} $r$ and 1.4 points on a held-out benchmark.
In-domain, the two readouts are within this spread, except \score{} on Qwen2-Audio, where the \jh{} is higher.
Held-out, \optio{} is 4--5 points higher on MMAU on Qwen2-Audio and 4--5 points lower on MMAR on Qwen3-Omni; these gaps, and the \score{} gap on Qwen2-Audio with the original recipe, are significant.
Single sets vary more than the means: two seeds of one run differed by up to 4 points of accuracy (NSynth) and 3.5 points of EER (In-the-Wild), so single-set differences of that size between single runs are not significant.

\begin{table}[h]
\centering\scriptsize
\caption{Final models (SFT $\to$ RLCD), mean $\pm$ standard deviation over three training seeds; means over the sets of each decision type, held-out: accuracy (\%).
Bold: the better readout of each pair; $^*$: significant difference (Welch $t$-test, $p<0.05$, not corrected for multiple tests).}
\label{tab:seeds}
\resizebox{\linewidth}{!}{\begin{tabular}{@{}llcccccc@{}}
\toprule
Backbone & Readout, recipe & \choice{} acc. & \noul{} EER & \score{} $r$ & MMAU & MMSU & MMAR \\
\midrule
Qwen2-Audio & Jev head, original & 81.3 $\pm$ 0.4 & \textbf{16.36} $\pm$ 0.18 & \textbf{0.831}$^*$ $\pm$ 0.004 & 61.8 $\pm$ 0.1 & 55.6 $\pm$ 1.2 & 45.6 $\pm$ 1.2 \\
 & Optio, original & \textbf{81.4} $\pm$ 0.5 & 16.41 $\pm$ 0.56 & 0.796 $\pm$ 0.007 & \textbf{66.3}$^*$ $\pm$ 0.2 & \textbf{57.0} $\pm$ 1.1 & \textbf{46.6} $\pm$ 0.3 \\
\cmidrule(lr){2-8}
 & Jev head, augmented & 81.2 $\pm$ 0.5 & 16.57 $\pm$ 0.29 & \textbf{0.824} $\pm$ 0.005 & 61.9 $\pm$ 1.4 & 56.1 $\pm$ 0.8 & 45.0 $\pm$ 0.6 \\
 & Optio, augmented & \textbf{81.5} $\pm$ 0.4 & \textbf{16.38} $\pm$ 0.15 & 0.800 $\pm$ 0.013 & \textbf{66.7}$^*$ $\pm$ 1.0 & \textbf{58.2} $\pm$ 1.3 & \textbf{48.3}$^*$ $\pm$ 0.8 \\
\addlinespace[3pt]
Qwen3-Omni & Jev head, original & 78.1 $\pm$ 1.1 & \textbf{12.82} $\pm$ 0.21 & \textbf{0.813} $\pm$ 0.006 & \textbf{76.9} $\pm$ 0.8 & \textbf{72.2} $\pm$ 0.4 & \textbf{70.6}$^*$ $\pm$ 0.6 \\
 & Optio, original & \textbf{78.4} $\pm$ 0.4 & 12.83 $\pm$ 0.30 & 0.810 $\pm$ 0.012 & 76.3 $\pm$ 0.6 & 71.8 $\pm$ 0.2 & 65.9 $\pm$ 0.8 \\
\cmidrule(lr){2-8}
 & Jev head, augmented & 78.3 $\pm$ 0.5 & 12.91 $\pm$ 0.22 & \textbf{0.810} $\pm$ 0.009 & \textbf{76.7} $\pm$ 0.8 & \textbf{72.4} $\pm$ 0.4 & \textbf{69.8}$^*$ $\pm$ 0.8 \\
 & Optio, augmented & \textbf{78.6} $\pm$ 0.0 & \textbf{12.62} $\pm$ 0.09 & 0.809 $\pm$ 0.013 & 75.2 $\pm$ 0.8 & 72.2 $\pm$ 0.3 & 65.6 $\pm$ 0.8 \\
\bottomrule
\end{tabular}
}
\end{table}

\begin{figure}[h]
\centering
\includegraphics[width=\linewidth]{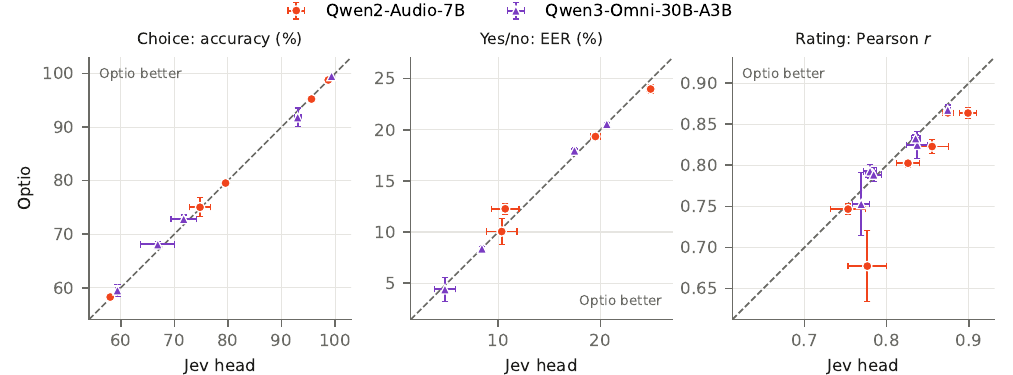}
\caption{In-domain parity of the final models (Qwen-Audio-Jev recipe, SFT + RLCD): each point is one test set, mean over three training seeds, bars $\pm$1 standard deviation.
Points on the dashed diagonal score the same with both readouts.
The main tables report the first seed.}
\label{fig:parity}
\end{figure}

\FloatBarrier

\section{Rank of the \optio{} map}
\label{app:rank}
Table~\ref{tab:rank} trains \optio{} without the optional maps (Eq.~\ref{eq:optio}, written $r = 0$) and with maps of rank $r$ (Eq.~\ref{eq:optiomap}), with everything else fixed (Qwen-Audio-Jev recipe, SFT).
On Qwen2-Audio, with the whole backbone fine-tuned, no rank is consistently better and the maps can be dropped: $r = 0$ is best or within 0.6 points on every \choice{} set and has the lowest EER on three of the four \noul{} sets, at equal \score{} correlations, though it is 2.2--3.6 points lower on MMAR.
On Qwen3-Omni, where LoRA adapts only the attention projections and the experts and router stay frozen, $r = 0$ is lower on most in-domain sets (NSynth $-$3.9, NonSpeech7k $-$2.3, In-the-Wild EER $+$2.4) and on MMAU and MMSU, though higher on MMAR, while $r = 64$ and $r = 512$ are equal. Our reading is that the restricted adaptation does not reshape the final states enough for them to be compared directly.
We use the smallest rank that gives the full result, which also matches the 64 rows of the \jh{}'s \choice{} matrix ($A$ and $B$ have 0.26\,M parameters, against 0.15\,M for the whole \jh{}).
We did not test this hypothesis further, for example with LoRA on Qwen2-Audio, whose LoRA would also adapt its dense MLPs.
The rank also matters for generation on Qwen2-Audio: through the LM head, the same SFT backbones transcribe LibriSpeech test-clean at 3.37, 3.30, 4.89 and 7.12 WER for $r = 0$, 64, 128 and 512 (base 3.33), with Clotho CIDEr between 26.3 and 28.2 for every rank (base 23.7).

\begin{table}[htbp]
\centering\footnotesize
\caption{Rank of the \optio{} map (SFT, Qwen-Audio-Jev recipe, test sets). $r = 0$: no map. $^\dagger$: the rank used in the paper; bold: the best rank of each backbone in each row.}
\label{tab:rank}
\begin{tabular}{lccccccc}
\toprule
 & \multicolumn{4}{c}{Qwen2-Audio (full FT)} & \multicolumn{3}{c}{Qwen3-Omni (LoRA)} \\
\cmidrule(lr){2-5}\cmidrule(lr){6-8}
Set, $r$ = & $0^\dagger$ & $64$ & $128$ & $512$ & $0$ & $64^\dagger$ & $512$ \\
\midrule
\multicolumn{8}{l}{\emph{\choice{} accuracy $\uparrow$}} \\
\hspace{0.6em}CochlScene & \textbf{79.7} & 79.5 & 79.1 & 79.5 & 73.4 & \textbf{73.9} & 73.8 \\
\hspace{0.6em}NSynth & 76.8 & 76.5 & \textbf{76.9} & \textbf{76.9} & 63.4 & \textbf{67.2} & \textbf{67.2} \\
\hspace{0.6em}NonSpeech7k & \textbf{95.4} & 95.2 & 93.9 & 94.9 & 90.9 & \textbf{93.2} & \textbf{93.2} \\
\hspace{0.6em}MELD & 58.4 & 58.9 & 58.1 & \textbf{59.0} & 59.9 & 60.1 & \textbf{60.3} \\
\hspace{0.6em}CV gender & 98.7 & \textbf{98.9} & \textbf{98.9} & 98.7 & \textbf{99.3} & \textbf{99.3} & \textbf{99.3} \\
\addlinespace[4pt]\multicolumn{8}{l}{\emph{\noul{} EER $\downarrow$}} \\
\hspace{0.6em}ClothoAQA & 19.40 & 19.18 & 19.60 & \textbf{18.94} & 18.77 & 18.71 & \textbf{18.45} \\
\hspace{0.6em}VoxCeleb1-O & \textbf{12.02} & 12.27 & 14.10 & 12.15 & 8.44 & 8.10 & \textbf{7.88} \\
\hspace{0.6em}PodSarc & \textbf{23.53} & 24.42 & 24.31 & 24.33 & 21.64 & 20.83 & \textbf{20.67} \\
\hspace{0.6em}In-the-Wild & \textbf{9.55} & 10.03 & 11.33 & 11.79 & 6.34 & 3.95 & \textbf{3.61} \\
\addlinespace[4pt]\multicolumn{8}{l}{\emph{\score{} Pearson $\uparrow$}} \\
\hspace{0.6em}NISQA overall & 0.830 & 0.824 & \textbf{0.832} & 0.827 & 0.854 & 0.872 & \textbf{0.873} \\
\hspace{0.6em}NISQA noise & 0.801 & 0.788 & \textbf{0.805} & 0.797 & 0.796 & \textbf{0.809} & \textbf{0.809} \\
\hspace{0.6em}NISQA coloration & 0.744 & 0.747 & \textbf{0.750} & 0.746 & 0.763 & 0.788 & \textbf{0.793} \\
\hspace{0.6em}NISQA discont. & \textbf{0.875} & 0.862 & 0.872 & 0.867 & 0.834 & 0.835 & \textbf{0.847} \\
\hspace{0.6em}NISQA loudness & 0.681 & 0.684 & \textbf{0.707} & 0.692 & 0.713 & \textbf{0.764} & 0.733 \\
\hspace{0.6em}VoiceMOS & 0.864 & 0.861 & \textbf{0.865} & 0.864 & 0.834 & \textbf{0.839} & 0.838 \\
\addlinespace[4pt]\multicolumn{8}{l}{\emph{Held-out accuracy $\uparrow$}} \\
\hspace{0.6em}MMAU & \textbf{66.5} & 65.2 & 66.1 & 65.4 & 74.2 & 76.8 & \textbf{77.2} \\
\hspace{0.6em}MMSU & \textbf{57.1} & 57.0 & \textbf{57.1} & 56.2 & 71.3 & 72.4 & \textbf{72.9} \\
\hspace{0.6em}MMAR & 45.1 & \textbf{48.7} & 47.3 & 48.1 & \textbf{66.7} & 64.1 & 63.1 \\
\bottomrule
\end{tabular}

\end{table}

\FloatBarrier
\section{Datasets and licences}
\label{app:data}
All models in this paper are trained on the datasets in Table~\ref{tab:licences}, which also lists their licences.
No dataset audio is redistributed.

\begin{table}[htbp]
\centering\small
\caption{Datasets, their licences or terms, and how we use them.}
\label{tab:licences}
\begin{tabular}{@{}lll@{}}
\toprule
Dataset (task) & Licence or terms & Use \\
\midrule
CochlScene~\citep{jeong2022cochlscene} (scene) & CC BY-SA 3.0 & train \\
NSynth~\citep{engel2017nsynth} (instrument) & CC BY 4.0 & train \\
NonSpeech7k~\citep{rashid2023nonspeech7k} (human sounds) & non-commercial & train \\
MELD~\citep{poria2019meld} (emotion) & GPL-3.0; audio copyrighted & train \\
Common Voice 11 zh-CN~\citep{ardila2020cv} (gender) & CC0 & train \\
VoxCeleb1~\citep{nagrani2017voxceleb} (same speaker) & CC BY 4.0 & train \\
Clotho-AQA~\citep{lipping2022clothoaqa} (yes/no question) & MIT; audio per-clip Freesound CC & train \\
PodSarc~\citep{li2025podsarc} (sarcasm) & CC BY-NC 4.0 & train \\
In-the-Wild~\citep{muller2022itw} (deepfake) & Apache-2.0 or CC BY-SA 4.0 & train \\
NISQA~\citep{mittag2021nisqa} (quality) & per source; AusTalk research only & train, test \\
BVCC~\citep{cooper21_ssw} (MOS) & BSD-3; Blizzard audio research only & train \\
\midrule
ESC-50~\citep{piczak2015esc} & CC BY-NC 3.0 & test only \\
MMAU~\citep{sakshi2024mmau}, MMAR~\citep{ma2025mmar} & CC BY-NC 4.0 & test only \\
MMSU~\citep{wang2026mmsu} & MIT & test only \\
LibriSpeech test-clean~\citep{panayotov2015librispeech} & CC BY 4.0 & test only \\
Clotho evaluation~\citep{drossos2020clotho} & per-clip Freesound CC & test only \\
\bottomrule
\end{tabular}
\end{table}

\section{Paraphrase table and AudioSet distractor pool}
\label{app:pools}
\paragraph{Option paraphrases.}
The paraphrases used in the augmented recipe were generated once by Qwen2.5-7B-Instruct, which was shown each label with its question and sibling options and asked for 10 paraphrases.
Paraphrases that exactly or nearly matched (string similarity $\ge 0.85$) a class label or any option of our paraphrase and question-following tests were dropped, so the training table and the tests share no wording, and the remaining entries were reviewed by hand.
The table has 185 paraphrases of 40 labels, for example \emph{inside a car} $\to$ \emph{car interior}, \emph{behind the wheel}.
Off-question options for a \choice{} example are drawn from the labels of the other \choice{} tasks; the MELD pool excludes the speaker-gender and voice labels used by the probe.

\paragraph{AudioSet distractors.}
The many-option test (\S\ref{sec:counts}) draws distractors from the AudioSet ontology~\citep{gemmeke2017audioset}.
We remove abstract and blacklisted classes; every class mapped to an ESC-50 class, with its ancestors (true but less specific descriptions) and descendants; classes whose names equal an ESC-50 label; and, in two manual passes over the remainder, near matches and sounds an ESC-50 clip could contain (for example \emph{car} for \emph{engine}, \emph{splash} for \emph{pouring water}, speech and environment classes). 169 names remain, mostly musical instruments and genres.
Every question keeps all 50 ESC-50 labels and adds $n - 50$ names sampled from this pool.

\FloatBarrier
\section{Result tables behind the figures}
\label{app:tables}
The values plotted in Figures~\ref{fig:levels}, \ref{fig:gen} and~\ref{fig:probe}, the many-option test of \S\ref{sec:sizes}, and the augmented recipe on the test sets (\S\ref{sec:robust}).

\begin{table}[htbp]
\centering\small
\caption{Accuracy (\%) on 1{,}000 ESC-50 questions with $n$ options (\S\ref{sec:sizes}); the \jh{} cannot be asked more than 64.
Bold: the better readout.}
\label{tab:manyopt}
\begin{tabular}{llcccccc}
\toprule
 & & \multicolumn{6}{c}{options $n$} \\
Backbone & Readout & 50 & 64 & 100 & 150 & 200 & 219 \\
\midrule
\multirow{2}{*}{Qwen2-Audio} & \jh{} & 23.1 & 17.3 & -- & -- & -- & -- \\
 & \optio{} & \textbf{90.6} & \textbf{90.1} & 88.5 & 85.6 & 82.4 & 80.6 \\
\midrule
\multirow{2}{*}{Qwen3-Omni} & \jh{} & 23.4 & 19.9 & -- & -- & -- & -- \\
 & \optio{} & \textbf{84.2} & \textbf{83.3} & 80.9 & 76.5 & 74.5 & 72.7 \\
\midrule
 & random guess & 2.0 & 1.6 & 1.0 & 0.7 & 0.5 & 0.5 \\
\bottomrule
\end{tabular}
\end{table}

\begin{table}[htbp]
\centering\small
\caption{Rating questions asked on $K$ levels (training uses only $K = 5$): mean absolute error between predicted and mean opinion score, on the 1--5 MOS scale. Bold: the better readout.}
\label{tab:levels}
\setlength{\tabcolsep}{4pt}
\begin{tabular}{llcccccccc}
\toprule
 & & \multicolumn{4}{c}{NISQA overall, $K=$} & \multicolumn{4}{c}{VoiceMOS, $K=$} \\
Backbone & Readout & 3 & 5 & 7 & 10 & 3 & 5 & 7 & 10 \\
\midrule
\multirow{2}{*}{Qwen2-Audio} & \jh{} & 1.09 & \textbf{0.41} & 0.55 & 0.72 & 1.17 & \textbf{0.36} & 0.66 & 0.91 \\
 & \optio{} & \textbf{0.58} & 0.44 & \textbf{0.53} & \textbf{0.64} & \textbf{0.64} & 0.37 & \textbf{0.54} & \textbf{0.75} \\
\midrule
\multirow{2}{*}{Qwen3-Omni} & \jh{} & 0.81 & \textbf{0.36} & \textbf{0.47} & 0.52 & 0.98 & 0.42 & \textbf{0.59} & 0.68 \\
 & \optio{} & \textbf{0.48} & 0.37 & 0.50 & \textbf{0.49} & \textbf{0.56} & \textbf{0.41} & 0.62 & \textbf{0.62} \\
\bottomrule
\end{tabular}
\end{table}

\begin{table}[htbp]
\centering\small
\caption{Open-ended generation through the original LM head after fine-tuning: LibriSpeech test-clean WER (\%, Whisper English text normalisation) / Clotho evaluation CIDEr ($\times$100).
Bold: the best of each column.}
\label{tab:gen}
\begin{tabular}{lcccc}
\toprule
 & \multicolumn{2}{c}{Qwen2-Audio-7B (full FT)} & \multicolumn{2}{c}{Qwen3-Omni-30B-A3B (LoRA)} \\
Backbone & WER $\downarrow$ & CIDEr $\uparrow$ & WER $\downarrow$ & CIDEr $\uparrow$ \\
\midrule
base (zero-shot) & 3.33 & 23.7 & \textbf{1.35} & 7.7 \\
\jh{}, original & 7.29 & 18.2 & 1.37 & \textbf{8.4} \\
\jh{}, augmented & 6.39 & 21.0 & 1.36 & \textbf{8.4} \\
\optio{}, original & 3.27 & 25.7 & 1.37 & 7.8 \\
\optio{}, augmented & \textbf{3.05} & \textbf{27.4} & 1.37 & 8.0 \\
\bottomrule
\end{tabular}
\end{table}

\begin{table}[htbp]
\centering\small
\caption{The fine-tuned backbones answering through their original LM head (option letter, Appendix~\ref{app:prompts}).
Accuracy (\%); bold: the best of each column.}
\label{tab:lmhead}
\begin{tabular}{lcccccc}
\toprule
 & \multicolumn{3}{c}{Qwen2-Audio-7B} & \multicolumn{3}{c}{Qwen3-Omni-30B-A3B (LoRA)} \\
Backbone & MMAU $\uparrow$ & MMSU $\uparrow$ & MMAR $\uparrow$ & MMAU $\uparrow$ & MMSU $\uparrow$ & MMAR $\uparrow$ \\
\midrule
zero-shot & 62.2 & 54.74 & \textbf{49.9} & 77.7 & 71.78 & 71.5 \\
\jh{}, original & 61.9 & 52.18 & 41.6 & \textbf{78.4} & 73.20 & 71.9 \\
\jh{}, augmented & 64.1 & 54.38 & 44.5 & 77.0 & 73.26 & 71.0 \\
\optio{}, original & 63.8 & 55.52 & 45.3 & 77.1 & 73.40 & \textbf{72.7} \\
\optio{}, augmented & \textbf{64.7} & \textbf{56.28} & 47.0 & 77.4 & \textbf{73.78} & 72.1 \\
\bottomrule
\end{tabular}
\end{table}

\begin{table}[htbp]
\centering\small
\caption{Following the question and the option text (\S\ref{sec:robust}); changes in accuracy points, shares in \%.
Bold: the better recipe of each readout.}
\label{tab:robust}
\resizebox{\linewidth}{!}{\begin{tabular}{lllccccc}
\toprule
 & & & \multicolumn{3}{c}{Off-question probe (MELD)} & \multicolumn{2}{c}{Option text} \\
\cmidrule(lr){4-6}\cmidrule(lr){7-8}
Backbone & Readout & Recipe & $\Delta$ acc. & picks (\%) $\downarrow$ & false options $\Delta$ & reworded: changed (\%) $\downarrow$ & duplicate $\Delta$ \\
\midrule
Qwen2-Audio & \jh{} & original & $-$20.5 & 38.5 & $-$0.8 & 6.3 & $-$1.6 \\
 & \jh{} & augmented & \textbf{$-$4.1} & \textbf{6.8} & \textbf{$-$0.6} & \textbf{4.3} & \textbf{$-$0.2} \\
\cmidrule(lr){2-8}
 & \optio{} & original & $-$16.9 & 32.5 & $-$0.7 & 8.8 & +0.1 \\
 & \optio{} & augmented & \textbf{$-$3.0} & \textbf{8.1} & \textbf{$-$0.2} & \textbf{4.7} & +0.1 \\
\midrule
Qwen3-Omni & \jh{} & original & $-$22.8 & 38.5 & $-$2.5 & 15.8 & $-$2.1 \\
 & \jh{} & augmented & \textbf{$-$13.5} & \textbf{23.5} & \textbf{$-$1.0} & \textbf{12.8} & \textbf{$-$0.7} \\
\cmidrule(lr){2-8}
 & \optio{} & original & $-$16.6 & 27.5 & $-$2.6 & 21.1 & \textbf{+0.0} \\
 & \optio{} & augmented & \textbf{$-$2.9} & \textbf{6.2} & \textbf{$-$1.3} & \textbf{18.8} & $-$0.1 \\
\bottomrule
\end{tabular}
}
\end{table}

\begin{table}[htbp]
\centering\small
\caption{Original vs augmented recipe on Qwen2-Audio-7B.
The \optio{} columns are the result; the \jh{} columns, trained with the same two recipes, are shown for reference.
Same layout as Table~\ref{tab:main-qwen2}, except that bold marks the better recipe for each readout.}
\label{tab:impr-qwen2}
\begin{tabular}{lcccc}
\toprule
 & \multicolumn{2}{c}{Optio} & \multicolumn{2}{c}{Jev head (reference)} \\
\cmidrule(lr){2-3}\cmidrule(lr){4-5}
Set & original & augmented & original & augmented \\
\midrule
\multicolumn{5}{l}{\emph{\choice: accuracy $\uparrow$ / ECE $\downarrow$}} \\
\hspace{0.6em}CochlScene & \textbf{79.9} / \textbf{7.6} & 79.8 / 8.2 & \textbf{79.8} / 8.7 & \textbf{79.8} / \textbf{7.0} \\
\hspace{0.6em}NSynth & \textbf{76.5} / 13.3 & 76.4 / \textbf{13.0} & 74.0 / 14.4 & \textbf{75.7} / \textbf{13.4} \\
\hspace{0.6em}NonSpeech7k & \textbf{95.9} / \textbf{2.5} & 95.6 / 2.7 & 95.4 / 3.0 & \textbf{96.3} / \textbf{2.6} \\
\hspace{0.6em}MELD & 58.5 / 5.9 & \textbf{59.1} / \textbf{5.2} & 57.5 / 7.3 & \textbf{57.9} / \textbf{6.8} \\
\hspace{0.6em}CV gender & \textbf{98.7} / \textbf{1.1} & \textbf{98.7} / 1.3 & 98.5 / 1.6 & \textbf{99.1} / \textbf{0.8} \\
\cmidrule(lr){2-5}
\hspace{0.6em}\emph{mean} & \textbf{81.9} / \textbf{6.1} & \textbf{81.9} / \textbf{6.1} & 81.1 / 7.0 & \textbf{81.8} / \textbf{6.1} \\
\addlinespace[4pt]\multicolumn{5}{l}{\emph{\noul: EER $\downarrow$ / ECE $\downarrow$}} \\
\hspace{0.6em}ClothoAQA & \textbf{19.26} / \textbf{8.1} & 19.35 / 8.3 & 20.03 / \textbf{8.3} & \textbf{19.40} / 9.6 \\
\hspace{0.6em}VoxCeleb1-O & \textbf{11.67} / 3.0 & 12.17 / \textbf{2.7} & \textbf{9.71} / 4.0 & 13.11 / \textbf{2.4} \\
\hspace{0.6em}PodSarc & 23.91 / \textbf{5.1} & \textbf{23.43} / 5.2 & \textbf{24.50} / 8.2 & 25.23 / \textbf{6.8} \\
\hspace{0.6em}In-the-Wild & \textbf{8.98} / \textbf{3.5} & 10.43 / 3.8 & 11.95 / 6.0 & \textbf{9.55} / \textbf{4.6} \\
\cmidrule(lr){2-5}
\hspace{0.6em}\emph{mean} & \textbf{15.96} / \textbf{5.0} & 16.35 / \textbf{5.0} & \textbf{16.55} / 6.6 & 16.82 / \textbf{5.8} \\
\addlinespace[4pt]\multicolumn{5}{l}{\emph{\score: Pearson $r$ $\uparrow$}} \\
\hspace{0.6em}NISQA overall & \textbf{0.823} & 0.796 & \textbf{0.840} & 0.839 \\
\hspace{0.6em}NISQA noise & 0.797 & \textbf{0.800} & 0.822 & \textbf{0.825} \\
\hspace{0.6em}NISQA coloration & \textbf{0.741} & 0.722 & \textbf{0.755} & 0.730 \\
\hspace{0.6em}NISQA discont. & \textbf{0.871} & 0.839 & 0.888 & \textbf{0.897} \\
\hspace{0.6em}NISQA loudness & \textbf{0.700} & 0.693 & \textbf{0.803} & 0.768 \\
\hspace{0.6em}VoiceMOS & \textbf{0.863} & 0.862 & \textbf{0.880} & \textbf{0.880} \\
\cmidrule(lr){2-5}
\hspace{0.6em}\emph{mean} & \textbf{0.799} & 0.785 & \textbf{0.831} & 0.823 \\
\addlinespace[4pt]\multicolumn{5}{l}{\emph{Held-out: accuracy $\uparrow$ ($\Delta$ vs zero-shot)}} \\
\hspace{0.6em}MMAU & 66.5 (+4.3) & \textbf{67.8} (+5.6) & \textbf{61.9} ($-$0.3) & 61.2 ($-$1.0) \\
\hspace{0.6em}MMSU & 57.1 (+2.3) & \textbf{57.8} (+3.1) & 55.0 (+0.3) & \textbf{55.1} (+0.4) \\
\hspace{0.6em}MMAR & 46.8 ($-$3.1) & \textbf{48.6} ($-$1.3) & \textbf{44.4} ($-$5.5) & 44.3 ($-$5.6) \\
\cmidrule(lr){2-5}
\hspace{0.6em}\emph{mean} & 56.8 & \textbf{58.1} & \textbf{53.8} & 53.5 \\
\bottomrule
\end{tabular}

\end{table}
\begin{table}[htbp]
\centering\small
\caption{Augmented recipe on Qwen3-Omni-30B-A3B (LoRA), same layout as Table~\ref{tab:impr-qwen2}.}
\label{tab:impr-qwen3}
\begin{tabular}{lcccc}
\toprule
 & \multicolumn{2}{c}{Optio} & \multicolumn{2}{c}{Jev head (reference)} \\
\cmidrule(lr){2-3}\cmidrule(lr){4-5}
Set & original & augmented & original & augmented \\
\midrule
\multicolumn{5}{l}{\emph{\choice: accuracy $\uparrow$ / ECE $\downarrow$}} \\
\hspace{0.6em}CochlScene & \textbf{73.0} / 3.8 & 72.4 / \textbf{3.3} & \textbf{72.3} / \textbf{2.0} & 71.8 / 3.4 \\
\hspace{0.6em}NSynth & 68.6 / \textbf{3.3} & \textbf{70.3} / 3.7 & \textbf{68.8} / \textbf{3.7} & 65.2 / 7.2 \\
\hspace{0.6em}NonSpeech7k & \textbf{93.8} / 3.5 & 92.7 / \textbf{2.4} & 93.7 / \textbf{3.1} & \textbf{94.3} / 4.0 \\
\hspace{0.6em}MELD & \textbf{58.6} / 5.2 & 58.2 / \textbf{3.2} & \textbf{59.5} / \textbf{7.8} & 58.5 / 8.1 \\
\hspace{0.6em}CV gender & \textbf{99.5} / \textbf{0.5} & 99.3 / 0.6 & \textbf{99.5} / \textbf{0.2} & \textbf{99.5} / \textbf{0.2} \\
\cmidrule(lr){2-5}
\hspace{0.6em}\emph{mean} & \textbf{78.7} / 3.2 & 78.6 / \textbf{2.7} & \textbf{78.7} / \textbf{3.4} & 77.8 / 4.6 \\
\addlinespace[4pt]\multicolumn{5}{l}{\emph{\noul: EER $\downarrow$ / ECE $\downarrow$}} \\
\hspace{0.6em}ClothoAQA & 18.02 / 3.5 & \textbf{17.49} / \textbf{2.5} & 17.34 / \textbf{1.4} & \textbf{16.91} / 1.5 \\
\hspace{0.6em}VoxCeleb1-O & \textbf{8.21} / 1.5 & 8.51 / \textbf{1.3} & 8.32 / \textbf{0.9} & \textbf{8.26} / 1.1 \\
\hspace{0.6em}PodSarc & \textbf{20.51} / \textbf{4.6} & 21.99 / 5.3 & \textbf{20.51} / \textbf{4.2} & 21.07 / \textbf{4.2} \\
\hspace{0.6em}In-the-Wild & 3.51 / 0.9 & \textbf{2.62} / \textbf{0.5} & 4.92 / \textbf{0.7} & \textbf{4.37} / 1.3 \\
\cmidrule(lr){2-5}
\hspace{0.6em}\emph{mean} & \textbf{12.56} / 2.6 & 12.65 / \textbf{2.4} & 12.77 / \textbf{1.8} & \textbf{12.65} / 2.0 \\
\addlinespace[4pt]\multicolumn{5}{l}{\emph{\score: Pearson $r$ $\uparrow$}} \\
\hspace{0.6em}NISQA overall & \textbf{0.870} & 0.866 & \textbf{0.871} & 0.863 \\
\hspace{0.6em}NISQA noise & 0.790 & \textbf{0.796} & 0.785 & \textbf{0.791} \\
\hspace{0.6em}NISQA coloration & \textbf{0.795} & 0.789 & \textbf{0.782} & 0.780 \\
\hspace{0.6em}NISQA discont. & 0.824 & \textbf{0.838} & \textbf{0.823} & 0.817 \\
\hspace{0.6em}NISQA loudness & \textbf{0.783} & 0.770 & \textbf{0.768} & 0.749 \\
\hspace{0.6em}VoiceMOS & 0.831 & \textbf{0.835} & \textbf{0.829} & 0.828 \\
\cmidrule(lr){2-5}
\hspace{0.6em}\emph{mean} & 0.815 & \textbf{0.816} & \textbf{0.810} & 0.805 \\
\addlinespace[4pt]\multicolumn{5}{l}{\emph{Held-out: accuracy $\uparrow$ ($\Delta$ vs zero-shot)}} \\
\hspace{0.6em}MMAU & \textbf{76.2} ($-$1.5) & 74.3 ($-$3.4) & 77.2 ($-$0.5) & \textbf{77.6} ($-$0.1) \\
\hspace{0.6em}MMSU & 72.0 (+0.2) & \textbf{72.6} (+0.9) & 72.1 (+0.3) & \textbf{72.7} (+0.9) \\
\hspace{0.6em}MMAR & 65.0 ($-$6.5) & \textbf{66.4} ($-$5.1) & \textbf{70.0} ($-$1.5) & 69.0 ($-$2.5) \\
\cmidrule(lr){2-5}
\hspace{0.6em}\emph{mean} & \textbf{71.1} & \textbf{71.1} & \textbf{73.1} & \textbf{73.1} \\
\bottomrule
\end{tabular}

\end{table}

\FloatBarrier
\section{Every metric per decision type}
\label{app:full}
Tables~\ref{tab:full-choice}--\ref{tab:full-score} report, for the Qwen-Audio-Jev recipe, the metrics Qwen-Audio-Jev reports for each decision type, plus ECE: accuracy and Brier score for \choice{}; accuracy at a 0.5 threshold, EER, ROC AUC and Brier score for \noul{}; MAE and RMSE on the MOS scale and Pearson and Spearman correlation for \score{}.
Bold marks the better readout at each stage (SFT, and SFT followed by RLCD).
Tables~\ref{tab:main-qwen2} and~\ref{tab:main-qwen3} give the main metrics of every set, behind Table~\ref{tab:main}.

\begin{table}[htbp]
\centering\small
\caption{Qwen2-Audio-7B, Qwen-Audio-Jev recipe, test sets (\%; held-out: change from zero-shot in brackets; MMAU: test-mini).
Bold: the better readout at each stage.}
\label{tab:main-qwen2}
\begin{tabular}{lcccc}
\toprule
 & \multicolumn{2}{c}{SFT} & \multicolumn{2}{c}{+RLCD} \\
\cmidrule(lr){2-3}\cmidrule(lr){4-5}
Set & Jev head & Optio & Jev head & Optio \\
\midrule
\multicolumn{5}{l}{\emph{\choice: accuracy $\uparrow$ / ECE $\downarrow$}} \\
\hspace{0.6em}CochlScene & 79.4 / 9.7 & \textbf{79.7} / \textbf{8.4} & 79.8 / 8.7 & \textbf{79.9} / \textbf{7.6} \\
\hspace{0.6em}NSynth & 74.2 / 16.8 & \textbf{76.8} / \textbf{13.8} & 74.0 / 14.4 & \textbf{76.5} / \textbf{13.3} \\
\hspace{0.6em}NonSpeech7k & 94.3 / 3.8 & \textbf{95.4} / \textbf{3.1} & 95.4 / 3.0 & \textbf{95.9} / \textbf{2.5} \\
\hspace{0.6em}MELD & \textbf{58.7} / 13.8 & 58.4 / \textbf{12.3} & 57.5 / 7.3 & \textbf{58.5} / \textbf{5.9} \\
\hspace{0.6em}CV gender & \textbf{98.7} / 1.3 & \textbf{98.7} / \textbf{1.2} & 98.5 / 1.6 & \textbf{98.7} / \textbf{1.1} \\
\cmidrule(lr){2-5}
\hspace{0.6em}\emph{mean} & 81.1 / 9.1 & \textbf{81.8} / \textbf{7.8} & 81.1 / 7.0 & \textbf{81.9} / \textbf{6.1} \\
\addlinespace[4pt]\multicolumn{5}{l}{\emph{\noul: EER $\downarrow$ / ECE $\downarrow$}} \\
\hspace{0.6em}ClothoAQA & 20.14 / 2.4 & \textbf{19.40} / \textbf{1.0} & 20.03 / 8.3 & \textbf{19.26} / \textbf{8.1} \\
\hspace{0.6em}VoxCeleb1-O & \textbf{9.95} / 4.1 & 12.02 / \textbf{3.9} & \textbf{9.71} / 4.0 & 11.67 / \textbf{3.0} \\
\hspace{0.6em}PodSarc & 24.90 / 5.8 & \textbf{23.53} / \textbf{5.6} & 24.50 / 8.2 & \textbf{23.91} / \textbf{5.1} \\
\hspace{0.6em}In-the-Wild & 11.95 / 7.2 & \textbf{9.55} / \textbf{3.7} & 11.95 / 6.0 & \textbf{8.98} / \textbf{3.5} \\
\cmidrule(lr){2-5}
\hspace{0.6em}\emph{mean} & 16.74 / 4.9 & \textbf{16.12} / \textbf{3.6} & 16.55 / 6.6 & \textbf{15.96} / \textbf{5.0} \\
\addlinespace[4pt]\multicolumn{5}{l}{\emph{\score: Pearson $r$ $\uparrow$}} \\
\hspace{0.6em}NISQA overall & \textbf{0.859} & 0.830 & \textbf{0.840} & 0.823 \\
\hspace{0.6em}NISQA noise & \textbf{0.818} & 0.801 & \textbf{0.822} & 0.797 \\
\hspace{0.6em}NISQA coloration & \textbf{0.767} & 0.744 & \textbf{0.755} & 0.741 \\
\hspace{0.6em}NISQA discont. & \textbf{0.895} & 0.875 & \textbf{0.888} & 0.871 \\
\hspace{0.6em}NISQA loudness & \textbf{0.787} & 0.681 & \textbf{0.803} & 0.700 \\
\hspace{0.6em}VoiceMOS & \textbf{0.878} & 0.864 & \textbf{0.880} & 0.863 \\
\cmidrule(lr){2-5}
\hspace{0.6em}\emph{mean} & \textbf{0.834} & 0.800 & \textbf{0.831} & 0.800 \\
\addlinespace[4pt]\multicolumn{5}{l}{\emph{Held-out: accuracy $\uparrow$ ($\Delta$ vs zero-shot)}} \\
\hspace{0.6em}MMAU & 62.2 (+0.0) & \textbf{66.5} (+4.3) & 61.9 ($-$0.3) & \textbf{66.5} (+4.3) \\
\hspace{0.6em}MMSU & 55.3 (+0.6) & \textbf{57.1} (+2.3) & 55.0 (+0.3) & \textbf{57.1} (+2.3) \\
\hspace{0.6em}MMAR & 44.8 ($-$5.1) & \textbf{45.1} ($-$4.8) & 44.4 ($-$5.5) & \textbf{46.8} ($-$3.1) \\
\cmidrule(lr){2-5}
\hspace{0.6em}\emph{mean} & 54.1 & \textbf{56.2} & 53.8 & \textbf{56.8} \\
\bottomrule
\end{tabular}

\end{table}

\begin{table}[htbp]
\centering\small
\caption{Qwen3-Omni-30B-A3B (LoRA), same layout as Table~\ref{tab:main-qwen2}; \optio{} with maps of rank 64.}
\label{tab:main-qwen3}
\begin{tabular}{lcccc}
\toprule
 & \multicolumn{2}{c}{SFT} & \multicolumn{2}{c}{+RLCD} \\
\cmidrule(lr){2-3}\cmidrule(lr){4-5}
Set & Jev head & Optio & Jev head & Optio \\
\midrule
\multicolumn{5}{l}{\emph{\choice: accuracy $\uparrow$ / ECE $\downarrow$}} \\
\hspace{0.6em}CochlScene & 72.9 / 5.5 & \textbf{73.9} / \textbf{4.2} & 72.3 / \textbf{2.0} & \textbf{73.0} / 3.8 \\
\hspace{0.6em}NSynth & 66.2 / 9.0 & \textbf{67.2} / \textbf{5.1} & \textbf{68.8} / 3.7 & 68.6 / \textbf{3.3} \\
\hspace{0.6em}NonSpeech7k & \textbf{93.7} / 2.8 & 93.2 / \textbf{2.2} & 93.7 / \textbf{3.1} & \textbf{93.8} / 3.5 \\
\hspace{0.6em}MELD & \textbf{60.8} / 11.9 & 60.1 / \textbf{9.1} & \textbf{59.5} / 7.8 & 58.6 / \textbf{5.2} \\
\hspace{0.6em}CV gender & \textbf{99.3} / \textbf{0.5} & \textbf{99.3} / \textbf{0.5} & \textbf{99.5} / \textbf{0.2} & \textbf{99.5} / 0.5 \\
\cmidrule(lr){2-5}
\hspace{0.6em}\emph{mean} & 78.6 / 5.9 & \textbf{78.7} / \textbf{4.2} & \textbf{78.7} / 3.4 & \textbf{78.7} / \textbf{3.2} \\
\addlinespace[4pt]\multicolumn{5}{l}{\emph{\noul: EER $\downarrow$ / ECE $\downarrow$}} \\
\hspace{0.6em}ClothoAQA & \textbf{18.17} / \textbf{3.2} & 18.71 / 4.6 & \textbf{17.34} / \textbf{1.4} & 18.02 / 3.5 \\
\hspace{0.6em}VoxCeleb1-O & 8.17 / \textbf{1.5} & \textbf{8.10} / 2.5 & 8.32 / \textbf{0.9} & \textbf{8.21} / 1.5 \\
\hspace{0.6em}PodSarc & 21.31 / \textbf{3.7} & \textbf{20.83} / 4.4 & \textbf{20.51} / \textbf{4.2} & \textbf{20.51} / 4.6 \\
\hspace{0.6em}In-the-Wild & 5.50 / \textbf{0.9} & \textbf{3.95} / 1.1 & 4.92 / \textbf{0.7} & \textbf{3.51} / 0.9 \\
\cmidrule(lr){2-5}
\hspace{0.6em}\emph{mean} & 13.29 / \textbf{2.3} & \textbf{12.90} / 3.1 & 12.77 / \textbf{1.8} & \textbf{12.56} / 2.6 \\
\addlinespace[4pt]\multicolumn{5}{l}{\emph{\score: Pearson $r$ $\uparrow$}} \\
\hspace{0.6em}NISQA overall & \textbf{0.873} & 0.872 & \textbf{0.871} & 0.870 \\
\hspace{0.6em}NISQA noise & 0.790 & \textbf{0.809} & 0.785 & \textbf{0.790} \\
\hspace{0.6em}NISQA coloration & 0.787 & \textbf{0.788} & 0.782 & \textbf{0.795} \\
\hspace{0.6em}NISQA discont. & \textbf{0.838} & 0.835 & 0.823 & \textbf{0.824} \\
\hspace{0.6em}NISQA loudness & 0.757 & \textbf{0.764} & 0.768 & \textbf{0.783} \\
\hspace{0.6em}VoiceMOS & 0.832 & \textbf{0.839} & 0.829 & \textbf{0.831} \\
\cmidrule(lr){2-5}
\hspace{0.6em}\emph{mean} & 0.813 & \textbf{0.818} & 0.810 & \textbf{0.815} \\
\addlinespace[4pt]\multicolumn{5}{l}{\emph{Held-out: accuracy $\uparrow$ ($\Delta$ vs zero-shot)}} \\
\hspace{0.6em}MMAU & \textbf{77.3} ($-$0.4) & 76.8 ($-$0.9) & \textbf{77.2} ($-$0.5) & 76.2 ($-$1.5) \\
\hspace{0.6em}MMSU & 72.1 (+0.3) & \textbf{72.4} (+0.6) & \textbf{72.1} (+0.3) & 72.0 (+0.2) \\
\hspace{0.6em}MMAR & \textbf{69.4} ($-$2.1) & 64.1 ($-$7.4) & \textbf{70.0} ($-$1.5) & 65.0 ($-$6.5) \\
\cmidrule(lr){2-5}
\hspace{0.6em}\emph{mean} & \textbf{72.9} & 71.1 & \textbf{73.1} & 71.1 \\
\bottomrule
\end{tabular}

\end{table}

\begin{table}[htbp]
\centering\footnotesize
\caption{\choice{}: every metric (test sets; accuracy and ECE in \%).}
\label{tab:full-choice}
\begin{tabular}{@{}lcccccc@{}}
\toprule
 & \multicolumn{3}{c}{Qwen2-Audio-7B} & \multicolumn{3}{c}{Qwen3-Omni-30B-A3B} \\
\cmidrule(lr){2-4}\cmidrule(lr){5-7}
Set / readout & Acc. $\uparrow$ & ECE $\downarrow$ & Brier $\downarrow$ & Acc. $\uparrow$ & ECE $\downarrow$ & Brier $\downarrow$ \\
\midrule
\multicolumn{7}{@{}l}{\emph{CochlScene}} \\
\hspace{0.6em}Jev head & 79.4 & 9.7 & 0.318 & 72.9 & 5.5 & 0.379 \\
\hspace{0.6em}Optio & \textbf{79.7} & \textbf{8.4} & \textbf{0.300} & \textbf{73.9} & \textbf{4.2} & \textbf{0.363} \\
\hspace{0.6em}Jev head +RLCD & 79.8 & 8.7 & 0.306 & 72.3 & \textbf{2.0} & 0.384 \\
\hspace{0.6em}Optio +RLCD & \textbf{79.9} & \textbf{7.6} & \textbf{0.297} & \textbf{73.0} & 3.8 & \textbf{0.372} \\
\addlinespace[3pt]
\multicolumn{7}{@{}l}{\emph{NSynth}} \\
\hspace{0.6em}Jev head & 74.2 & 16.8 & 0.420 & 66.2 & 9.0 & 0.464 \\
\hspace{0.6em}Optio & \textbf{76.8} & \textbf{13.8} & \textbf{0.374} & \textbf{67.2} & \textbf{5.1} & \textbf{0.445} \\
\hspace{0.6em}Jev head +RLCD & 74.0 & 14.4 & 0.411 & \textbf{68.8} & 3.7 & 0.431 \\
\hspace{0.6em}Optio +RLCD & \textbf{76.5} & \textbf{13.3} & \textbf{0.371} & 68.6 & \textbf{3.3} & \textbf{0.427} \\
\addlinespace[3pt]
\multicolumn{7}{@{}l}{\emph{NonSpeech7k}} \\
\hspace{0.6em}Jev head & 94.3 & 3.8 & 0.095 & \textbf{93.7} & 2.8 & \textbf{0.105} \\
\hspace{0.6em}Optio & \textbf{95.4} & \textbf{3.1} & \textbf{0.081} & 93.2 & \textbf{2.2} & 0.108 \\
\hspace{0.6em}Jev head +RLCD & 95.4 & 3.0 & 0.076 & 93.7 & \textbf{3.1} & \textbf{0.105} \\
\hspace{0.6em}Optio +RLCD & \textbf{95.9} & \textbf{2.5} & \textbf{0.071} & \textbf{93.8} & 3.5 & 0.107 \\
\addlinespace[3pt]
\multicolumn{7}{@{}l}{\emph{MELD}} \\
\hspace{0.6em}Jev head & \textbf{58.7} & 13.8 & 0.596 & \textbf{60.8} & 11.9 & 0.557 \\
\hspace{0.6em}Optio & 58.4 & \textbf{12.3} & \textbf{0.576} & 60.1 & \textbf{9.1} & \textbf{0.548} \\
\hspace{0.6em}Jev head +RLCD & 57.5 & 7.3 & 0.582 & \textbf{59.5} & 7.8 & \textbf{0.555} \\
\hspace{0.6em}Optio +RLCD & \textbf{58.5} & \textbf{5.9} & \textbf{0.562} & 58.6 & \textbf{5.2} & 0.559 \\
\addlinespace[3pt]
\multicolumn{7}{@{}l}{\emph{CV gender}} \\
\hspace{0.6em}Jev head & \textbf{98.7} & 1.3 & \textbf{0.025} & \textbf{99.3} & \textbf{0.5} & 0.012 \\
\hspace{0.6em}Optio & \textbf{98.7} & \textbf{1.2} & \textbf{0.025} & \textbf{99.3} & \textbf{0.5} & \textbf{0.011} \\
\hspace{0.6em}Jev head +RLCD & 98.5 & 1.6 & 0.030 & \textbf{99.5} & \textbf{0.2} & 0.012 \\
\hspace{0.6em}Optio +RLCD & \textbf{98.7} & \textbf{1.1} & \textbf{0.025} & \textbf{99.5} & 0.5 & \textbf{0.011} \\
\addlinespace[3pt]
\multicolumn{7}{@{}l}{\emph{mean}} \\
\hspace{0.6em}Jev head & 81.1 & 9.1 & 0.291 & 78.6 & 5.9 & 0.303 \\
\hspace{0.6em}Optio & \textbf{81.8} & \textbf{7.8} & \textbf{0.271} & \textbf{78.7} & \textbf{4.2} & \textbf{0.295} \\
\hspace{0.6em}Jev head +RLCD & 81.1 & 7.0 & 0.281 & \textbf{78.7} & 3.4 & 0.297 \\
\hspace{0.6em}Optio +RLCD & \textbf{81.9} & \textbf{6.1} & \textbf{0.265} & \textbf{78.7} & \textbf{3.2} & \textbf{0.295} \\
\bottomrule
\end{tabular}

\end{table}
\begin{table}[htbp]
\centering\footnotesize
\setlength{\tabcolsep}{3.5pt}
\caption{\noul{}: every metric (test sets; accuracy, EER and ECE in \%).}
\label{tab:full-noul}
\begin{tabular}{@{}lcccccccccc@{}}
\toprule
 & \multicolumn{5}{c}{Qwen2-Audio-7B} & \multicolumn{5}{c}{Qwen3-Omni-30B-A3B} \\
\cmidrule(lr){2-6}\cmidrule(lr){7-11}
Set / readout & Acc. $\uparrow$ & EER $\downarrow$ & AUC $\uparrow$ & Brier $\downarrow$ & ECE $\downarrow$ & Acc. $\uparrow$ & EER $\downarrow$ & AUC $\uparrow$ & Brier $\downarrow$ & ECE $\downarrow$ \\
\midrule
\multicolumn{11}{@{}l}{\emph{ClothoAQA}} \\
\hspace{0.6em}Jev head & \textbf{80.3} & 20.14 & 0.877 & 0.141 & 2.4 & \textbf{81.6} & \textbf{18.17} & \textbf{0.889} & \textbf{0.133} & \textbf{3.2} \\
\hspace{0.6em}Optio & 79.8 & \textbf{19.40} & \textbf{0.880} & \textbf{0.140} & \textbf{1.0} & 81.1 & 18.71 & 0.887 & 0.136 & 4.6 \\
\hspace{0.6em}Jev head +RLCD & 79.7 & 20.03 & 0.875 & 0.151 & 8.3 & \textbf{82.7} & \textbf{17.34} & 0.892 & \textbf{0.129} & \textbf{1.4} \\
\hspace{0.6em}Optio +RLCD & \textbf{80.0} & \textbf{19.26} & \textbf{0.880} & \textbf{0.148} & \textbf{8.1} & 82.1 & 18.02 & \textbf{0.893} & 0.131 & 3.5 \\
\addlinespace[3pt]
\multicolumn{11}{@{}l}{\emph{VoxCeleb1-O}} \\
\hspace{0.6em}Jev head & \textbf{90.4} & \textbf{9.95} & \textbf{0.955} & \textbf{0.078} & 4.1 & 91.9 & 8.17 & \textbf{0.968} & 0.062 & \textbf{1.5} \\
\hspace{0.6em}Optio & 88.8 & 12.02 & 0.941 & 0.089 & \textbf{3.9} & \textbf{92.2} & \textbf{8.10} & \textbf{0.968} & \textbf{0.061} & 2.5 \\
\hspace{0.6em}Jev head +RLCD & \textbf{90.7} & \textbf{9.71} & \textbf{0.957} & \textbf{0.076} & 4.0 & 91.9 & 8.32 & \textbf{0.968} & \textbf{0.062} & \textbf{0.9} \\
\hspace{0.6em}Optio +RLCD & 88.8 & 11.67 & 0.945 & 0.087 & \textbf{3.0} & \textbf{92.0} & \textbf{8.21} & \textbf{0.968} & \textbf{0.062} & 1.5 \\
\addlinespace[3pt]
\multicolumn{11}{@{}l}{\emph{PodSarc}} \\
\hspace{0.6em}Jev head & 74.7 & 24.90 & 0.825 & 0.175 & 5.8 & 78.4 & 21.31 & \textbf{0.877} & \textbf{0.144} & \textbf{3.7} \\
\hspace{0.6em}Optio & \textbf{76.5} & \textbf{23.53} & \textbf{0.835} & \textbf{0.167} & \textbf{5.6} & \textbf{78.9} & \textbf{20.83} & 0.876 & 0.145 & 4.4 \\
\hspace{0.6em}Jev head +RLCD & 75.3 & 24.50 & 0.828 & 0.177 & 8.2 & \textbf{78.7} & \textbf{20.51} & \textbf{0.879} & \textbf{0.144} & \textbf{4.2} \\
\hspace{0.6em}Optio +RLCD & \textbf{76.0} & \textbf{23.91} & \textbf{0.843} & \textbf{0.164} & \textbf{5.1} & \textbf{78.7} & \textbf{20.51} & 0.878 & \textbf{0.144} & 4.6 \\
\addlinespace[3pt]
\multicolumn{11}{@{}l}{\emph{In-the-Wild}} \\
\hspace{0.6em}Jev head & 91.9 & 11.95 & 0.946 & 0.075 & 7.2 & 95.8 & 5.50 & 0.993 & 0.028 & \textbf{0.9} \\
\hspace{0.6em}Optio & \textbf{94.9} & \textbf{9.55} & \textbf{0.948} & \textbf{0.045} & \textbf{3.7} & \textbf{97.2} & \textbf{3.95} & \textbf{0.995} & \textbf{0.021} & 1.1 \\
\hspace{0.6em}Jev head +RLCD & 93.6 & 11.95 & 0.943 & 0.061 & 6.0 & 96.3 & 4.92 & 0.992 & 0.028 & \textbf{0.7} \\
\hspace{0.6em}Optio +RLCD & \textbf{95.0} & \textbf{8.98} & \textbf{0.952} & \textbf{0.043} & \textbf{3.5} & \textbf{97.2} & \textbf{3.51} & \textbf{0.995} & \textbf{0.021} & 0.9 \\
\addlinespace[3pt]
\multicolumn{11}{@{}l}{\emph{mean}} \\
\hspace{0.6em}Jev head & 84.4 & 16.74 & \textbf{0.901} & 0.117 & 4.9 & 86.9 & 13.29 & \textbf{0.932} & 0.092 & \textbf{2.3} \\
\hspace{0.6em}Optio & \textbf{85.0} & \textbf{16.12} & \textbf{0.901} & \textbf{0.110} & \textbf{3.6} & \textbf{87.4} & \textbf{12.90} & 0.931 & \textbf{0.091} & 3.1 \\
\hspace{0.6em}Jev head +RLCD & 84.8 & 16.55 & 0.901 & 0.116 & 6.6 & 87.4 & 12.77 & \textbf{0.933} & 0.091 & \textbf{1.8} \\
\hspace{0.6em}Optio +RLCD & \textbf{84.9} & \textbf{15.96} & \textbf{0.905} & \textbf{0.110} & \textbf{5.0} & \textbf{87.5} & \textbf{12.56} & \textbf{0.933} & \textbf{0.090} & 2.6 \\
\bottomrule
\end{tabular}

\end{table}
\begin{table}[htbp]
\centering\footnotesize
\setlength{\tabcolsep}{4pt}
\caption{\score{}: every metric (test sets; MAE and RMSE on the MOS scale).}
\label{tab:full-score}
\begin{tabular}{@{}lcccccccc@{}}
\toprule
 & \multicolumn{4}{c}{Qwen2-Audio-7B} & \multicolumn{4}{c}{Qwen3-Omni-30B-A3B} \\
\cmidrule(lr){2-5}\cmidrule(lr){6-9}
Set / readout & MAE $\downarrow$ & RMSE $\downarrow$ & $r$ $\uparrow$ & $\rho$ $\uparrow$ & MAE $\downarrow$ & RMSE $\downarrow$ & $r$ $\uparrow$ & $\rho$ $\uparrow$ \\
\midrule
\multicolumn{9}{@{}l}{\emph{NISQA overall}} \\
\hspace{0.6em}Jev head & \textbf{0.376} & \textbf{0.493} & \textbf{0.859} & \textbf{0.853} & 0.361 & 0.469 & \textbf{0.873} & 0.874 \\
\hspace{0.6em}Optio & 0.415 & 0.537 & 0.830 & 0.832 & \textbf{0.357} & \textbf{0.468} & 0.872 & \textbf{0.875} \\
\hspace{0.6em}Jev head +RLCD & \textbf{0.420} & \textbf{0.549} & \textbf{0.840} & \textbf{0.830} & 0.367 & \textbf{0.483} & \textbf{0.871} & \textbf{0.875} \\
\hspace{0.6em}Optio +RLCD & 0.434 & 0.559 & 0.823 & 0.820 & \textbf{0.365} & 0.485 & 0.870 & 0.873 \\
\addlinespace[3pt]
\multicolumn{9}{@{}l}{\emph{NISQA noise}} \\
\hspace{0.6em}Jev head & \textbf{0.400} & \textbf{0.519} & \textbf{0.818} & \textbf{0.833} & 0.417 & 0.548 & 0.790 & 0.793 \\
\hspace{0.6em}Optio & 0.419 & 0.533 & 0.801 & 0.811 & \textbf{0.396} & \textbf{0.521} & \textbf{0.809} & \textbf{0.801} \\
\hspace{0.6em}Jev head +RLCD & \textbf{0.403} & \textbf{0.517} & \textbf{0.822} & \textbf{0.826} & 0.423 & 0.558 & 0.785 & \textbf{0.785} \\
\hspace{0.6em}Optio +RLCD & 0.419 & 0.537 & 0.797 & 0.796 & \textbf{0.422} & \textbf{0.547} & \textbf{0.790} & 0.784 \\
\addlinespace[3pt]
\multicolumn{9}{@{}l}{\emph{NISQA coloration}} \\
\hspace{0.6em}Jev head & \textbf{0.413} & \textbf{0.526} & \textbf{0.767} & \textbf{0.755} & \textbf{0.368} & \textbf{0.474} & 0.787 & 0.777 \\
\hspace{0.6em}Optio & 0.427 & 0.537 & 0.744 & 0.743 & 0.379 & 0.485 & \textbf{0.788} & \textbf{0.785} \\
\hspace{0.6em}Jev head +RLCD & 0.438 & 0.558 & \textbf{0.755} & \textbf{0.737} & 0.373 & 0.483 & 0.782 & 0.772 \\
\hspace{0.6em}Optio +RLCD & \textbf{0.427} & \textbf{0.532} & 0.741 & 0.736 & \textbf{0.364} & \textbf{0.465} & \textbf{0.795} & \textbf{0.790} \\
\addlinespace[3pt]
\multicolumn{9}{@{}l}{\emph{NISQA discont.}} \\
\hspace{0.6em}Jev head & \textbf{0.336} & \textbf{0.429} & \textbf{0.895} & \textbf{0.879} & \textbf{0.420} & \textbf{0.530} & \textbf{0.838} & \textbf{0.820} \\
\hspace{0.6em}Optio & 0.363 & 0.458 & 0.875 & 0.854 & \textbf{0.420} & 0.531 & 0.835 & 0.816 \\
\hspace{0.6em}Jev head +RLCD & \textbf{0.346} & \textbf{0.443} & \textbf{0.888} & \textbf{0.871} & 0.460 & 0.583 & 0.823 & 0.806 \\
\hspace{0.6em}Optio +RLCD & 0.368 & 0.465 & 0.871 & 0.855 & \textbf{0.454} & \textbf{0.580} & \textbf{0.824} & \textbf{0.808} \\
\addlinespace[3pt]
\multicolumn{9}{@{}l}{\emph{NISQA loudness}} \\
\hspace{0.6em}Jev head & \textbf{0.383} & \textbf{0.496} & \textbf{0.787} & \textbf{0.756} & \textbf{0.396} & \textbf{0.511} & 0.757 & 0.734 \\
\hspace{0.6em}Optio & 0.453 & 0.580 & 0.681 & 0.656 & 0.414 & 0.519 & \textbf{0.764} & \textbf{0.755} \\
\hspace{0.6em}Jev head +RLCD & \textbf{0.368} & \textbf{0.476} & \textbf{0.803} & \textbf{0.772} & \textbf{0.394} & 0.506 & 0.768 & 0.752 \\
\hspace{0.6em}Optio +RLCD & 0.431 & 0.564 & 0.700 & 0.667 & 0.399 & \textbf{0.495} & \textbf{0.783} & \textbf{0.767} \\
\addlinespace[3pt]
\multicolumn{9}{@{}l}{\emph{VoiceMOS}} \\
\hspace{0.6em}Jev head & \textbf{0.359} & \textbf{0.451} & \textbf{0.878} & \textbf{0.877} & 0.416 & 0.512 & 0.832 & 0.832 \\
\hspace{0.6em}Optio & 0.368 & 0.464 & 0.864 & 0.867 & \textbf{0.404} & \textbf{0.503} & \textbf{0.839} & \textbf{0.837} \\
\hspace{0.6em}Jev head +RLCD & \textbf{0.359} & \textbf{0.454} & \textbf{0.880} & \textbf{0.878} & 0.416 & 0.515 & 0.829 & 0.826 \\
\hspace{0.6em}Optio +RLCD & 0.369 & 0.468 & 0.863 & 0.866 & \textbf{0.413} & \textbf{0.514} & \textbf{0.831} & \textbf{0.829} \\
\addlinespace[3pt]
\multicolumn{9}{@{}l}{\emph{mean}} \\
\hspace{0.6em}Jev head & \textbf{0.378} & \textbf{0.486} & \textbf{0.834} & \textbf{0.825} & 0.396 & 0.507 & 0.813 & 0.805 \\
\hspace{0.6em}Optio & 0.407 & 0.518 & 0.799 & 0.794 & \textbf{0.395} & \textbf{0.504} & \textbf{0.818} & \textbf{0.812} \\
\hspace{0.6em}Jev head +RLCD & \textbf{0.389} & \textbf{0.499} & \textbf{0.831} & \textbf{0.819} & 0.405 & 0.521 & 0.810 & 0.803 \\
\hspace{0.6em}Optio +RLCD & 0.408 & 0.521 & 0.799 & 0.790 & \textbf{0.403} & \textbf{0.514} & \textbf{0.815} & \textbf{0.808} \\
\bottomrule
\end{tabular}

\end{table}

\end{document}